\documentclass[sigconf,screen]{acmart}
\usepackage{array}
\usepackage{subcaption}

\ifdefined\pdfsuppressptexinfo
\fi
\hypersetup{pdfauthor={Daijin Yang, Erica Kleinman, Casper Harteveld}}

\copyrightyear{2027}
\acmYear{2027}
\setcopyright{cc}
\setcctype{by}
\acmConference[CHI '27]{Proceedings of the 2027 CHI Conference on Human Factors in Computing Systems}{May 10--14, 2027}{Pittsburgh, PA, USA}
\acmBooktitle{Proceedings of the 2027 CHI Conference on Human Factors in Computing Systems (CHI '27), May 10--14, 2027, Pittsburgh, PA, USA}
\acmDOI{10.1145/3856830.3876640}
\acmISBN{979-8-4007-3071-9/2027/05}

\begin{document}

\title[Making Co-Creativity Observable\ldots]{Making Co-Creativity Observable: Mapping Claims to Evidence in Evaluations of Generative AI Creativity Support Tools at CHI}

\author{Daijin Yang}
\affiliation{%
  \institution{Northeastern University}
  \city{Boston}
  \state{Massachusetts}
  \country{USA}}
\email{yang.dai@northeastern.edu}

\author{Erica Kleinman}
\affiliation{%
  \institution{Northeastern University}
  \city{Boston}
  \state{Massachusetts}
  \country{USA}}
\email{e.kleinman@northeastern.edu}

\author{Casper Harteveld}
\affiliation{%
  \institution{Northeastern University}
  \city{Boston}
  \state{Massachusetts}
  \country{USA}}
\email{c.harteveld@northeastern.edu}

\begin{abstract}
               Generative AI increasingly participates in creative work, and studies of GenAI-based Creativity Support Tools make many claims. Whether these claims can be trusted and compared depends on their evidence. Prior reviews note claim-measure mismatches, yet which evidence supports which claim remains unclear. We conducted a scoping review of 202 CHI papers, tracing 1,741 claims to their evidence. We identified 12 dimensions in three themes: studies evaluate not only what systems offer (System Affordances) but also how people and AI work together (Interactional Dynamics) and what co-creation yields (Co-Creative Gains). Across these dimensions, alignment was high but narrow: 88\% of claims were directly aligned, many by claiming only what participants perceived, and claims about lasting effects were rarely backed by later evidence. Building on these findings, we propose a claim-level workflow for designing and appraising studies and judging which findings are comparable, supporting more rigorous evaluation in human-AI co-creativity and HCI.
\end{abstract}



\makeatletter
\ifdefined\Gread@transgrouptrue
  \let\savedtransgrouptrue\Gread@transgrouptrue
  \let\Gread@transgrouptrue\Gread@transgroupfalse
\fi
\maketitle
\ifdefined\savedtransgrouptrue
  \let\Gread@transgrouptrue\savedtransgrouptrue
\fi
\makeatother
\setlength{\emergencystretch}{1.5em}

\section{Introduction}

Generative AI (GenAI) has become an increasingly prominent part of
creative-interaction research. At the ACM CHI Conference on Human Factors
in Computing Systems (CHI), recent work examined AI-supported
writing~\cite{Reza2024ABScribe,Carrera2026AddEgg},
storytelling~\cite{Fan2025WordsWonder,Ma2026NarrativeLoom},
ideation~\cite{Shaer2024Brainwriting,Wang2025AIdeation},
design~\cite{Tao2025DesignWeaver,Peng2026DesignTrace,yang2026comedy},
and other forms of creative practice~\cite{Kim2025Amuse,Yoo2026SoundStager}. These developments build on a longstanding HCI (Human-Computer Interaction) interest in Creativity Support Tools (CSTs), which examines how interactive systems can support and shape human creative activity~\cite{frich2019mapping}. As GenAI systems become more capable of generating and refining creative content, they can take a more active role in the creative process. This shift has renewed interest in human-AI co-creativity and in the design of CSTs that structure how people and generative systems contribute to creative work.

 Studies of GenAI-based CSTs make many evaluative claims about these   tools: conclusions such as that a tool supports ideation or that users felt ownership of the result. Whether such claims can be trusted, and whether they can be compared across studies, depends on the evidence behind each one.
GenAI makes this question more pressing. As generative systems take a more active role in co-creation, agency, initiative, and contribution can become distributed across human and AI participants~\cite{moruzzi2024user,rezwana2023cofi,zhang2025agency}. A claim about agency, for example, may rest on participants' perceived control, on how they steered the AI during the task, or on contribution patterns in interaction logs. These observations capture different phenomena, so interpreting a study requires knowing which evidence stands behind which claim.

Prior reviews have surveyed how CSTs and co-creative systems are evaluated (Section~\ref{sec:related}). They report frequent self-report, short observation windows, and widespread study-specific measures, and they caution that what a study measures can diverge from what it claims~\cite{remy2020evaluating,cox2025beyond,ahsan2026measure}. Because these reviews characterize each paper or study as a whole, they do not show which evidence supports which claim within a study, how often claims and evidence diverge, or whether similar findings across studies rest on comparable evidence. Answering these questions requires examining evaluation at the level of individual   claims, as argument-based validation does when it checks each inference from evidence to claim \cite{kane2013validating}.

We  take this approach in a methodology-focused scoping review~\cite{wobbrock2016research} of GenAI-based CST evaluations published at  CHI, linking each evaluative claim to the evidence behind it. Following prior HCI work, we understand CSTs as digital systems with creativity-focused features that support users across one or more phases of the creative process~\cite{frich2019mapping}. We include studies in which participants interact with such systems through a study-defined or meaningfully structured creative task and within a study-designed interaction  setting, which we call structured tasks. We thus exclude unrestricted or purely naturalistic use of general-purpose GenAI services.  We bound the corpus to  CHI, which holds the research community and its review norms constant while we examine  how claims are  supported. Requiring structured  tasks also makes  clear which  human-AI interaction was evaluated, so that studies can be compared.

Within this scope, we ask:

\begin{itemize}
\item \textbf{RQ1.} What dimensions of human-AI co-creativity are evaluated in empirical studies of GenAI-based Creativity Support Tools at CHI?
\item \textbf{RQ2. }How are these evaluated dimensions made empirically observable through evidence sources, instruments and measures, evaluation timing, analytic procedures, and methodological reporting  practices, and how closely does that evidence support each claim?
\end{itemize}

 We reviewed 202 CHI papers (2020--2026) that evaluate GenAI-based CSTs through structured tasks. We identified 1,741 evaluative claims in the results and discussion sections of these papers, and the 1,216 evidence sources used to support them. For RQ1, starting from existing frameworks, we grouped the claims into 12 dimensions in three themes. For RQ2, we coded what each evidence source observed: participant reports, interaction, or artifacts. We also coded its instrument, who provided or judged the data, and when. Finally, we coded whether each claim was directly aligned with its linked evidence. We used generalized estimating equations (GEE) to compare evidence types across themes.

 This review makes three contributions, each answering one question about a claim: what it concerns, whether its evidence supports it, and whether it can be compared across studies. \begin{itemize}
\item It identifies 12 evaluation dimensions in three themes: what systems offer (\textbf{System Affordances}), how people and AI work together (\textbf{Interactional Dynamics}), and what co-creation leads to (\textbf{Co-Creative Gains}). The dimensions separate properties that existing frameworks group together, since a result on one does not show another (e.g., a system that is easy to use is not necessarily reliable). \item It finds that most claims (87.8\%) were directly aligned with their evidence, partly because many asserted only what participants perceived, which participant reports, the most common evidence, can show directly. Claims about lasting effects were rarely backed by later evidence. \item It proposes a four-stage claim-level workflow for planning a study or checking a finished one: state what a claim asserts, choose evidence that can show it, choose an instrument, and check whether the evidence covers the claim's participants and time frame. Applied across studies, it shows which findings can be combined even when instruments differ.
\end{itemize}
Together, these contributions can support more rigorous evaluation of human-AI co-creativity and, more broadly, of HCI research.

\section{Related Reviews}
\label{sec:related}

 Several  reviews have examined both the design of co-creative systems and the methods used to evaluate them. We discuss them to show where a claim-level review adds to this work.

\subsection{From Creativity Support Tools to Co-Creative Partners}
\label{sec:related-cocreativity}

 CST research has long examined how interactive systems shape creative activity \cite{frich2019mapping}. GenAI-based CSTs take a more active part: they can propose directions, generate content, critique work in progress, and transform artifacts. Reviews of these systems describe the tasks they support and how proactive the AI is \cite{singh2025systematic}. A second line of work examines how people and AI share the work. Rezwana and Maher's COFI framework \cite{rezwana2023cofi} describes turn-taking, initiative, and communication; Issak et al.'s MOSAAIC framework \cite{issak2025mosaaic} divides control into autonomy, initiative, and authority; and Zhang et al. \cite{zhang2025agency} review how agency is distributed. This work explains what co-creative systems do and how people work with them, but evaluation is not its focus.

\subsection{Reviews of CST and Co-Creativity Evaluation}
\label{sec:related-evaluation}

Other reviews focus on evaluation. Conclusions about creativity depend on how researchers define and measure it~\cite{plucker2004why,runco2012standard,silvia2008assessing}. Remy et al.~\cite{remy2020evaluating} examined 113 CST  papers: most  were short, few involved domain  experts, and papers often stated the goal of the tool rather than the goal of its evaluation. Across 173 CST papers, Cox et al.~\cite{cox2025beyond} found that user-experience  and ad hoc measures were common, especially in studies of human-AI  collaboration, and that the same measure could carry opposite meanings: some studies read shorter interaction time as efficiency, others read longer time as engagement. GenAI reviews likewise report frequent subjective measures~\cite{heigl2026genai} and few longitudinal studies~\cite{heigl2026genai,holzner2025genai}. Karimi et al.~\cite{karimi2018evaluating} organized co-creativity evaluation around who evaluates, what, when, and how. Ahsan et al.~\cite{ahsan2026measure} distinguished process- and product-oriented evaluation across 74  publications and cautioned that claims about agency or ownership may be evaluated only through artifact metrics.  Table \ref{tab:prior-work} compares these reviews with ours. Although ours is limited to CHI, it covers more papers (202) than any of them.

\subsection{From Method Inventories to Claim-Evidence Relationships}
\label{sec:related-gap}

 Together, these reviews show that what a study measures may not match what it claims. Because they describe evaluation at the paper, study, or system level (Table \ref{tab:prior-work}), they do not show which claims are affected or how often.  Validity research gives a basis for such a check: evidence supports a claim only if it measures the property the claim is about, and each step from evidence to claim needs its own support \cite{flake2020measurement,wallach2025measurement,kane2013validating}. HCI reviews have applied this idea to measures, examining how usability was measured \cite{hornbaek2006current} and how transparently measures were reported \cite{aeschbach2021transparency}. A well-validated measure can still be used for a claim it does not address; we therefore apply the idea to individual claims.  If the link between each claim and its evidence is not visible, readers cannot judge which conclusions a study actually supports, and findings with the same label cannot safely be compared or combined across studies.  Existing guidance for designing evaluations is general: measures should match the study's goals \cite{ahsan2026measure,remy2020evaluating}. By tracing each claim to its evidence, we show in more detail which evidence studies used for each kind of claim and how well it fit.

\begin{table*}[t]

\centering
\caption{\textbf{Prior work on CST and co-creativity evaluation.} Works are compared by research question, scope, unit of analysis, and what each observes about how measures relate to claims.}
\Description{Comparison of prior work on CST and co-creativity evaluation with this review, in five columns: work, main question (paraphrased), corpus and scope, unit of analysis, and what each observes about measures and claims. Remy et al.: how CSTs are evaluated; 113 CST papers, ACM DL, 1999-2018; unit paper; papers often stated the tool's goal rather than the evaluation's, and process, outcome, and usability evaluations were often not distinguished. Cox et al.: which outcomes and measures CST evaluations address; 173 CST papers, ACM DL, 2015-2024; unit outcome measure; the same measure can be read in opposite ways and ad hoc measures were common. Karimi et al.: who evaluates, what, when, and how in co-creative systems; conceptual framework with six example systems; unit system; different targets call for different methods, without a mapping between them. Ahsan et al.: how creativity is conceptualized and measured in human-AI co-creativity; 74 publications (42 empirical) from ACM DL, IEEE Xplore, Scopus, and Google Scholar through 2025; unit study; studies differ in what they treat as evidence of creativity, placed on a process-outcome continuum. This review: which dimensions are evaluated and how well evidence supports each claim; 202 GenAI-CST papers at CHI, 2020-2026; unit claim linked to its evidence; evidence varied with what was claimed, and most claims were directly aligned with their evidence, often because they asserted only a perception.}
\label{tab:prior-work}
\setlength{\tabcolsep}{5pt}
\renewcommand{\arraystretch}{1.16}
\small
\begin{tabular}{>{\raggedright\arraybackslash}p{0.11\linewidth}|>{\raggedright\arraybackslash}p{0.19\linewidth}|>{\raggedright\arraybackslash}p{0.15\linewidth}|>{\raggedright\arraybackslash}p{0.13\linewidth}|>{\raggedright\arraybackslash}p{0.30\linewidth}}
\hline
\textbf{\textit{Work}} & \textbf{\textit{Main question}}* & \textbf{\textit{Corpus and scope}} & \textbf{\textit{Unit}} & \textbf{\textit{On measures and claims}} \\
\hline\hline
Remy et~al.~\cite{remy2020evaluating} & How are CSTs evaluated: methods, duration, participants, creativity metrics? & 113 CST papers, ACM DL, 1999--2018 & Paper & Papers often stated the tool's goal rather than the evaluation's; evaluations of process, outcome, and usability were often not distinguished. \\
Cox et~al.~\cite{cox2025beyond} & Which outcomes and measures do CST evaluations address? & 173 CST papers, ACM DL, 2015--2024 & Outcome measure & The same measure can be read in opposite ways (interaction time as efficiency or engagement); ad hoc measures were common. \\
Karimi et~al.~\cite{karimi2018evaluating} & Who evaluates, what, when, and how in co-creative systems? & Conceptual framework, six example systems & System & Different evaluation targets call for different methods; no mapping between them is specified. \\
Ahsan et~al.~\cite{ahsan2026measure} & How is creativity conceptualized and measured in human-AI co-creativity? & 74 publications (42 empirical), ACM DL, IEEE Xplore, Scopus, Google Scholar, through 2025 & Study &  Studies differ in what they treat as evidence of creativity; each study is placed on a process--outcome continuum. \\
\hline\hline
\textbf{This review} &  Which dimensions of co-creativity are evaluated, and how well does the evidence support each claim? &  202 GenAI-CST papers, CHI, 2020--2026 &  Claim, linked to its evidence &  Evidence varied with what was claimed; most claims were directly aligned with their evidence, often because they asserted only a perception. \\
\hline
\end{tabular}
\par\smallskip\raggedright\footnotesize*Paraphrased for brevity.

\end{table*}

\section{Methods}

\subsection{Search and Study Selection}
\label{sec:search}

We conducted a methodology-focused scoping review and preregistered the review protocol on OSF.\footnote{\url{https://doi.org/10.17605/OSF.IO/BVJYT}} We report the search and study-selection process following PRISMA-S and PRISMA-ScR guidance~\cite{rethlefsen2021prismas,tricco2018prisma}. The  corpus consists of peer-reviewed full papers published at the ACM CHI Conference on Human Factors in Computing Systems (CHI). We searched the ACM Digital Library on 3 July 2026 in its Anywhere field, which covers metadata and full text, limiting results to full papers in the CHI proceedings up to and including CHI 2026, with no lower date limit. No papers were added by hand.

 The Boolean query was organized around three concept blocks corresponding to the review scope~\cite{bramer2018systematic,issak2025mosaaic}. The first captured human-AI or computational co-creativity, restricting retrieval to work in which AI participated in or supported creative activity. The second captured creative tasks and domains, ensuring that creativity was a substantive part of the activity. The third captured empirical evaluation, restricting retrieval to studies that generated evidence about system use or effects rather than reporting only system designs or technical contributions.  We included synonymous and related terms within each block  \cite{hausner2012routine,rethlefsen2021prismas,issak2025mosaaic} (Figure \ref{fig:search-query}) but omitted broad verbs such as \textit{exploring}, \textit{understanding}, and   investigating, which are common in papers that report no evaluation.

    We chose a single venue by design. A single venue holds the research community, review norms, and publication expectations constant, so differences in claims and evidence are less likely to reflect venue. Venue-bounded reviews have been used in the same way to characterize research practice at CHI \cite{pang2025llmification} and CHI PLAY \cite{aeschbach2021transparency}. CHI, the main HCI venue, alone yielded 202 papers and 1,741 claims, enough for claim-level analysis and for checks on subsets of the corpus. Section \ref{sec:limitations} discusses what this choice means for generalization.

\begin{figure*}[t]
\centering
\fbox{%
\begin{minipage}{0.96\textwidth}
\small
\textbf{Full Boolean Search Query}

\vspace{0.5em}
\ttfamily\raggedright

("human-AI" OR "human AI" OR "human-agent" OR
"human-computer co-creation" OR "human-computer co-creativity" OR
"human-computer creativity" OR "human-computational creativity" OR
"mixed-initiative" OR "co-creation" OR co-creat* OR cocreat* OR
"collaborative creativity" OR "computational creativity" OR
"computational co-creativity" OR "creativity support" OR
"creativity support tool" OR "creativity support tools" OR
"creative assistant" OR "AI-assisted creativity" OR
"AI-supported creativity" OR "computer-assisted creativity" OR
"computer-supported creativity" OR "interactive creativity")

\vspace{0.6em}
\rmfamily\textbf{AND}
\vspace{0.6em}

\ttfamily
(creativ* OR "creative task" OR "creative process" OR
"creative work" OR "creative artifact" OR "creative artifacts" OR
ideat* OR "idea generation" OR "creative writing" OR storytelling OR
"visual art" OR "visual arts" OR "creative design" OR
"design ideation" OR sketching OR drawing OR music OR
"game design" OR humor OR "divergent thinking")

\vspace{0.6em}
\rmfamily\textbf{AND}
\vspace{0.6em}

\ttfamily
(evaluat* OR measur* OR assess* OR "user study" OR "user studies" OR
experiment* OR survey OR surveys OR interview OR interviews OR
"artifact rating" OR "expert rating" OR "crowd rating" OR
"creativity rating" OR "log analysis" OR "think-aloud" OR
"think aloud" OR "empirical study" OR "empirical evaluation")

\end{minipage}%
}
\caption{\textbf{Full Boolean query used to search the ACM Digital Library CHI full-paper collections.} The three blocks capture human-AI or computational co-creativity, creative tasks and domains, and empirical evaluation, respectively.}
\Description{Boxed Boolean search query used to retrieve CHI full papers from the ACM Digital Library. The query contains three parenthesized concept blocks joined by AND. The first block combines synonyms for human-AI or computational co-creativity and creativity-support systems; the second combines terms for creative tasks and domains such as ideation, writing, storytelling, visual art, design, music, game design, and divergent thinking; and the third combines terms for empirical evaluation such as evaluation, measurement, user studies, experiments, surveys, interviews, ratings, log analysis, think-aloud, and empirical studies. Terms within each block are joined by OR.}
\label{fig:search-query}
\end{figure*}

We assessed each paper using a set of predefined exclusion criteria. A paper was excluded if it met one or more of the following conditions:

\begin{enumerate}
\item[\textbf{E1.}] \textbf{Non-GenAI system:} The evaluated system was not a generative AI system. We treated a system as GenAI when a learned generative model, whether a foundation model or a task-specific model (e.g., GAN, VAE, or generative sequence models), produced or transformed creative content in the evaluated interaction, judged by its function in the study rather than the architecture named.

\item[\textbf{E2.}] \textbf{No human-system interaction:} Participants did not interact with the evaluated system as part of the empirical study, including studies limited to pre-design interviews or requirements gathering.

\item[\textbf{E3.}] \textbf{No meaningful creative task:} Participants did not generate, develop, or meaningfully shape novel or expressive ideas or artifacts. Routine productivity, retrieval, classification, annotation, transcription, and narrowly technical tasks were excluded unless they involved substantive creative or expressive decision-making.

\item[\textbf{E4.}] \textbf{No meaningful GenAI contribution:} The GenAI system did not meaningfully contribute to the creative process through activities such as ideation, generation, critique, refinement, recommendation, selection, transformation, or production.

\item[\textbf{E5.}] \textbf{No relevant empirical evaluation:} The paper did not report empirical evidence relevant to human-AI creative interaction. This included papers reporting only technical model performance, benchmark scores, algorithmic outputs, computational metrics, or system demonstrations without empirical evaluation data.

\item[\textbf{E6.}] \textbf{No structured evaluation task:} The empirical evaluation did not include a study-defined, assigned, or meaningfully structured creative task.

\item[\textbf{E7.}] \textbf{No study-designed interaction setting:} The study relied solely on unrestricted use of a provider's standard GenAI interface, without a custom interface, structured workflow, study-specific configuration, or explicit interaction guidance.

\item[\textbf{E8.}] \textbf{Insufficient information:} Eligibility could not be determined from the available full text and accessible supplementary information.
\end{enumerate}

Screening proceeded in two stages and was conducted by one author, with records managed in Zotero and without automated or AI-assisted screening tools; uncertain cases were discussed with co-authors and the decisions recorded. We first screened titles and abstracts against the exclusion criteria, excluding a record only when an exclusion criterion was clearly met. Potentially eligible or ambiguous records were retained for full-text screening. During full-text screening, we examined the system description, creative task, interaction setting, study design, results, and accessible supplementary materials where necessary to determine eligibility.

\begin{figure}[t]
    \centering
    \includegraphics[width=\columnwidth]{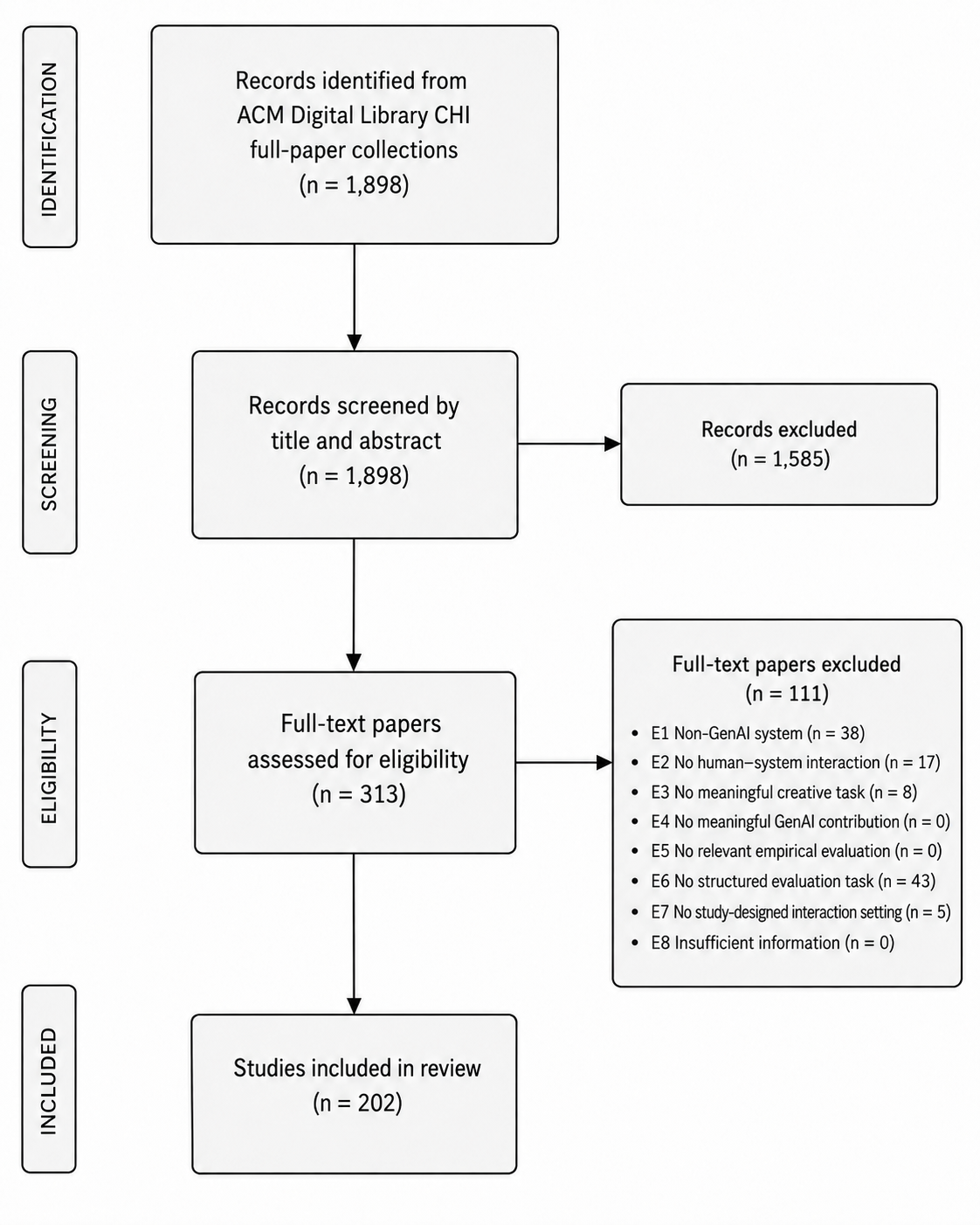}
    \caption{\textbf{PRISMA flow diagram showing identification, screening, full-text assessment, and inclusion of studies in the final CHI corpus.}}
    \Description{PRISMA flow diagram with four stages. Identification: 1,898 records from the ACM Digital Library CHI full-paper collections. Screening: all 1,898 records were screened by title and abstract and 1,585 were excluded. Eligibility: 313 full-text papers were assessed and 111 were excluded, 38 for a non-GenAI system (E1), 17 for no human-system interaction (E2), 8 for no meaningful creative task (E3), 43 for no structured evaluation task (E6), and 5 for no study-designed interaction setting (E7); no paper was excluded under E4, E5, or E8. Included: 202 studies.}
    \label{fig:prisma}
\end{figure}

The search returned 1,898 CHI full-paper records. Title and abstract screening excluded 1,585 records that were clearly outside the review scope, leaving 313 papers for full-text assessment.  Each paper excluded  at full text was assigned  the first applicable criterion  in the order E1-E8. Of the 313 papers assessed, 111 were excluded: 38 because the evaluated system was not GenAI (E1), 17 because participants did not interact with the evaluated system (E2), 8 because the study did not involve a meaningful creative task (E3), 43 because the evaluation did not include a study-defined or meaningfully structured creative task (E6), and 5 because the study did not provide a study-designed interaction setting (E7). No paper was assigned E4, E5, or E8 as its primary exclusion  reason. The remaining 202 papers formed the   corpus (Figure \ref{fig:prisma});  the supplementary material lists them with the study IDs used in this paper.

Two checks suggest that the search was broad enough: it retrieved both papers in the protocol's seed set, two in-scope studies identified before the search~\cite{lee2022coauthor,chung2022talebrush}, and all 20 clearly eligible CHI papers cited by a recent scoping review of human-AI co-creation~\cite{zhang2025agency}.

\subsection{Data Extraction and Coding}
\label{sec:data-extraction}

We developed a structured extraction workbook around three linked components: \textit{study-level information},  \textit{claims}, and \textit{evidence sources}. Study-level coding captured characteristics used to describe the corpus, such as publication year and creative domain.  Claims captured \textit{what }aspects of human-AI co-creativity were evaluated, while  evidence sources captured the empirical observations used to support those evaluations.
We separated dimensions from evidence sources because one dimension could be supported by multiple evidence sources, while one evidence source could contribute to multiple dimensions.
This structure preserved the many-to-many relationship between evaluation dimensions and evidence sources and reflected prior distinctions concerning what is evaluated, how and when evaluation occurs, and who performs it~\cite{karimi2018evaluating}.
Coding followed a directed content-analysis approach~\cite{hsieh2005three}: initial categories were informed by prior creativity and co-creativity literature, while codes were refined or extended when the empirical findings were not adequately represented by the existing framework.

\subsubsection{\textbf{RQ1: Evaluation dimensions}}
\label{sec:rq1-coding}

 The unit of analysis for RQ1 was the evaluative claim. Following Toulmin's model of argument, on which argument-based validation builds \cite{toulmin2003uses,kane2013validating}, a claim is a conclusion supported by data. Here, a claim is a paper's conclusion about one evaluated property, such as users' sense of ownership. We took claims from each paper's Results and from Discussion passages that interpret those results, because this is where papers draw conclusions from the data they report. When a paper stated the same result more than once, we counted it as one claim.

   Each claim was then coded at two levels. The first was its evaluation target, using the four targets of Karimi et al. \cite{karimi2018evaluating} (Creative product, Creative process, User creativity, and User-system interaction) plus a boundary category for claims that fit none of them. Coding targets let us compare our results with this framework (Figure \ref{fig:dimension-transition}). The second was a code for the specific property evaluated, such as \textit{user agency/control}. We began with 12 starting codes and added new codes when a claim fit none of them. Nine starting codes were informed by prior creativity and co-creativity work, including Karimi et al. \cite{karimi2018evaluating} and COFI \cite{rezwana2023cofi}. Three were specific to this review: User ownership/authorship, Trust/reliance, and Boundary/attribution. They reflect concerns that GenAI makes central: who owns and receives credit for co-created work \cite{draxler2024ghostwriter,epstein2023art}, and how far users can rely on AI output \cite{lee2004trust}. Table \ref{tab:evaluation-dimensions} gives the source of each.

  The 12 starting codes covered 1,428 of the 1,741 claims (82\%; Figure \ref{fig:dimension-transition}); the other 313 received 265 new codes. These stayed close to each paper's wording, so many were used only once or were near-synonyms (e.g., cognitive load and interaction burden). We merged codes that concerned the same property, first into 33 intermediate codes and then into 13 dimensions, each with a definition and inclusion and exclusion rules. One of these, general process support, proved too broad: its claims mostly concerned other properties, such as interaction quality or ideation. We reassigned these 240 claims to ten of the other dimensions by claim content, leaving 12.

   To compare evidence across broader kinds of properties, we then grouped the 12 dimensions into higher-order themes through axial coding. We assigned each dimension by asking what the evaluated property belongs to: (1) the system, that is, what its design makes available to users, even when a claim concerns how users perceive or use it; (2) the relationship between people and AI, that is, how they coordinate and attribute contributions and experience the collaboration; or (3) the results of co-creation for the work, the person, or others. Through iterative comparison and author discussion, these became \textbf{System Affordances}, \textbf{Interactional Dynamics}, and \textbf{Co-Creative Gains}. We formed the themes from the content of the dimensions before analyzing their evidence, so differences in evidence between themes are not built into the themes. The evaluation targets informed this grouping but did not determine it; the themes are an interpretive grouping, not statistical clusters.

\subsubsection{\textbf{RQ2: Methods, measures, and evidentiary support}}
\label{sec:rq2-coding}

To characterize how each evaluation dimension was made empirically observable, we traced five complementary features of its evidentiary support: what empirical object was observed, how observations were elicited or measured, who provided or evaluated them, when they were collected, and how they were analyzed. We additionally recorded instrument provenance and methodological reporting because these properties affect whether an operationalization can be interpreted and compared across studies.

The primary coding unit was a distinct \textit{evaluation evidence source}, defined as a body of observations generated through a common measurement, elicitation, observation, recording, judgment, or computational procedure. Independently generated observations were coded separately, whereas multiple analyses applied to the same underlying observations remained one evidence source.

Each evidence source was assigned to one of three mutually exclusive higher-order types according to what empirical object the observations represented. This organization draws on established distinctions between participants' reported experience, observable behavior during interaction, and direct assessment of performance or outcomes~\cite{hornbaek2006current,doherty2018construal,williams2017measuring,amabile1982social}. We operationalized these as \textbf{participant-reported evidence}, capturing participants' perceptions, judgments, experiences, or accounts; \textbf{interaction-based evidence}, capturing observable or recorded human-AI behavior as co-creative activity unfolded; and \textbf{artifact/performance-based evidence}, capturing direct assessment of resulting artifacts, outputs, task outcomes, or demonstrated performance. Evidence-source type was determined by the empirical object represented by the observations rather than by the instrument used to obtain them. This distinction allowed the same instrument format to contribute different forms of evidence depending on what was assessed.

For each evidence source, we separately coded the instrument or elicitation format, respondent or evaluator role, evaluation timing, instrument provenance, and analysis procedure. Instrument provenance distinguished existing, adapted, and study-specific instruments so that we could assess the extent to which evaluations relied on reusable versus  study-specific operationalizations. Where a standardized or otherwise named instrument could be identified, we additionally recorded its name and the construct for which it was used. This allowed us to identify recurring instruments and examine how they mapped onto the 12 evaluation dimensions.

For each evidence source, we also coded whether reliability-related and validity- or credibility-related evidence was reported. Reliability-related coding captured reported evidence concerning the consistency, repeatability, or agreement of a measure or judgment procedure when such assessment was applicable.
Reliability assessment was treated as applicable when consistency or agreement was a meaningful property of how the evidence was generated, including multi-item measures, observations involving human coding or multiple raters, and logs, computational metrics, and task outcomes that required processing or scoring. Reliability assessment was considered not applicable when consistency or agreement was not a meaningful property of the evidence, such as directly recorded counts, events, or completion times, single-item measures, and qualitative approaches that do not use coder agreement as a quality criterion.  We coded 68 of the 1,216 sources as not applicable.

Sources for which reliability assessment was not applicable were coded separately and excluded from the corresponding denominator; among applicable sources, we distinguished between those with and without reported reliability-related evidence. Validity- or credibility-related coding captured reported justification or evidence concerning whether the operationalization supported the intended interpretation, including validity evidence for quantitative measures and credibility-related procedures for qualitative evidence. These codes characterize what was reported in the paper rather than whether such assessment necessarily occurred during the underlying research process.

Claim-evidence alignment was coded separately  for each claim. For each  claim, we considered   all  evidence the authors reported in support of  it. We did not independently judge whether the system was effective; instead, we assessed how closely the reported evidence supported the authors' own evaluative conclusion. Claims within one dimension could concern different facets of a property: what a design offers, what users did, or what users perceived~\cite{hornbaek2006current,williams2017measuring,draxler2024ghostwriter}. \textit{Direct} meant that the evidence  addressed the claimed property and facet, within the claim's scope and participants. For example, Paper S011~\cite{s11} claimed that AI support improved technology acceptance and measured the components of that construct, finding higher perceived usefulness, ease of use, and behavioral intention under full AI support. \textit{Partial} meant that the evidence addressed the claimed property but fell short of the claim in scope (covering only part of the property), inference (supporting a narrower or more immediate conclusion, such as anticipated rather than observed adoption), or population (coming from participants other than those the claim concerned). For example, in Paper S105~\cite{s105}, musicians said they needed integration with their digital audio workstations, and the authors concluded that such integration would affect future adoption, which the study did not test. Evidence about a different facet of the claimed property, or about a related property, such as participant reports offered for a claim about what users did, also counted as partial. No claim lacked relevant evidence entirely, so every claim was coded either direct or partial.

\subsubsection{\textbf{Coding procedure and refinement}}
\label{sec:coding-procedure}

 Primary extraction was conducted by one researcher using a structured workbook and codebook. The codebook was refined in stages. About one-third of the studies were coded first to test the workbook and coding rules, and a further subset was coded with the revised rules before the remaining studies. When a coding rule changed, earlier studies it could affect were re-examined.

    Ambiguous cases, and decisions about which codes to merge and which theme a dimension belongs to, were discussed among the authors and documented. A dimension that could fit more than one theme was assigned by the main property its claims asserted; for example, \textit{user agency/control} belongs to \textbf{System Affordances} because the design sets the control users have (Section \ref{sec:system-affordances}).
After primary coding was completed, we conducted a post-coding validation with a second coder. The second coder first independently coded a calibration set of 10 heterogeneous papers. The coders compared these cases to identify recurrent ambiguities and clarify operational decision rules. Because this stage was used to calibrate application of the codebook, agreement on the calibration papers was not included in the final reliability analysis. The resulting coding rules were then frozen before independent validation.

The second coder subsequently coded a fresh validation sample of 45 papers while blinded to the primary coder's labels. The validation sample contained 402  claims and 277  evidence sources  (all sources from the 45 papers). The second coder classified   claims already delimited by the primary coder,  using the final 12 dimensions and receiving each reconstructed claim or evidence summary and its links but not the labels; the validation therefore tests whether classifications are reproducible given the   claims, not how claims were identified or linked.
 Table~\ref{tab:agreement} reports agreement for every coded field. The coders agreed on 73.1\% of dimension labels ($\kappa=.694$) and 81.3\% of theme labels ($\kappa=.704$);  most disagreements on dimensions (75 of 108) also crossed themes, and the most frequent pairs are listed in Table \ref{tab:agreement}. For alignment, the coders agreed on 86.6\% of   claims, but $\kappa$ was only .226. Because nearly nine in ten   claims were direct, chance agreement was already high, which lowers $\kappa$. We therefore also computed Gwet's AC1, which is less sensitive to such imbalance~\cite{gwet2008computing}; it was .838. Agreement was high on direct alignment (.93) and low on partial alignment (.29).  Overall, the second coder coded direct more often than the primary coder (94.0\% vs. 87.1\% of validation claims), so the second coder's codes would raise, not lower, the reported share of direct alignment. For timing, exact agreement across six categories was 59.2\%, often because the coders separated adjacent post-task categories differently. The two distinctions our conclusions rest on, whether evidence was collected during the task and whether it came from follow-up, reached 93.1\% and   93.9\% agreement. Disagreements were subsequently reviewed for adjudication and used to identify any remaining coding-boundary issues before finalizing the dataset.

Because this validation took   claims  and evidence links as given, the second coder also ran two checks. First, for a stratified random sample of 40   claims, the second coder compared each   claim with the paper's Results and the Discussion passages that interpret them. Most   claims were faithful (34 of 40). Correcting the discrepancies would change the evidence types linked to one   claim and would move three   claims between direct and partial alignment. Second, for five other papers, all claims were listed from scratch and checked by the second coder. Only 3 of 95 claims had been substantively missed, and none of 38 evidence sources. These samples do not estimate corpus-wide error rates, but they indicate that reconstruction and linking did not inflate the reported alignment.

\begin{table*}[t]

\centering
\caption{\textbf{Second-coder agreement on the validation sample (45 papers).} Agreement is exact percentage agreement and $\kappa$ is Cohen's kappa. Analysis procedure allowed several codes per source, so it is reported as exact-set agreement and mean Jaccard similarity. Because claim-evidence alignment was concentrated in the direct category, Gwet's AC1 and category-specific positive agreement are also reported. Themes were derived from each coder's dimension labels.}
\Description{Second-coder agreement on the validation sample of 45 papers, with columns for coded field, percentage agreement, Cohen's kappa, and additional statistics. For 402 claims: 12 evaluation dimensions 73.1 percent, kappa .694; theme (derived) 81.3 percent, kappa .704; claim-evidence alignment 86.6 percent, kappa .226, with Gwet's AC1 .838 and positive agreement .93 for direct and .29 for partial. For 277 evidence sources: evidence type (3 groups) 92.1 percent, kappa .868; instrument or elicitation format 93.1 percent, kappa .916; respondent or evaluator role 90.3 percent, kappa .813; evaluation timing (6 categories) 59.2 percent, kappa .493; collected during the task 93.1 percent, kappa .83; follow-up 93.9 percent, kappa .51; analysis procedure (multi-label) 70.8 percent exact-set agreement, mean Jaccard .829. A note lists the most frequent dimension confusions among 108 disagreements: interaction quality vs. iteration/refinement support (9); exploration/ideation support vs. user creative capability (8); and three pairs with 6 each.}
\label{tab:agreement}
\setlength{\tabcolsep}{5pt}
\renewcommand{\arraystretch}{1.16}
\small
\begin{tabular}{>{\raggedright\arraybackslash}p{0.38\linewidth}|>{\centering\arraybackslash}p{0.11\linewidth}|>{\centering\arraybackslash}p{0.08\linewidth}|>{\raggedright\arraybackslash}p{0.30\linewidth}}
\hline
\textbf{\textit{Coded field}} & \textbf{\textit{Agreement}} & $\boldsymbol{\kappa}$ & \textbf{\textit{Additional}} \\
\hline\hline
\multicolumn{4}{l}{\textit{\textbf{Claims ($n = 402$)}}} \\
\hline
12 evaluation dimensions & 73.1\% & .694 & \\
Theme (derived) & 81.3\% & .704 & \\
Claim-evidence alignment & 86.6\% & .226 & AC1 = .838; positive agreement: direct .93, partial .29 \\
\hline\hline
\multicolumn{4}{l}{\textit{\textbf{Evidence sources ($n = 277$)}}} \\
\hline

Evidence type (3 groups) & 92.1\% & .868 & \\
Instrument or elicitation format & 93.1\% & .916 & \\
Respondent or evaluator role & 90.3\% & .813 & \\
Evaluation timing (6 categories) & 59.2\% & .493 & \\
\quad Collected during the task (yes/no) & 93.1\% & .83 & \\
\quad Follow-up (yes/no) & 93.9\% & .51 & \\
Analysis procedure (multi-label) & 70.8\% & --- & Mean Jaccard = .829 \\
\hline\hline
\multicolumn{4}{p{0.94\linewidth}}{\textit{Most frequent dimension confusions (of 108 disagreements):} interaction quality vs.\ iteration/refinement support (9); exploration/ideation support vs.\ user creative capability (8); exploration/ideation vs.\ iteration/refinement support, creative output vs.\ interaction quality, and creative output vs.\ system trustworthiness and reliance (6 each).} \\
\hline
\end{tabular}

\end{table*}

\subsubsection{\textbf{Analysis procedure}}
\label{sec:analysis}

Overall evidence-source characteristics were summarized using evidence-source or paper counts as reported in the Results. Evaluation dimensions were reported using both  claim and paper counts, because a paper could contain multiple analytically distinct evaluations. For comparisons across evaluation dimensions and the higher-order \textbf{System Affordances}, \textbf{Interactional Dynamics}, and \textbf{Co-Creative Gains} themes, percentages were calculated at the paper level within each dimension or theme, with each paper counted once for a given evidence characteristic. Because the same evidence source could support multiple evaluation dimensions, dimension- and theme-linked counts were non-exclusive. Claim-evidence alignment was summarized across  claims. Named instruments were summarized by their frequency of use and their links to the specific evaluation dimensions for which they were employed.

We also conducted marginal logistic generalized estimating equation (GEE) analyses to examine whether selected methodological characteristics differed across \textbf{System Affordances}-, \textbf{Interactional Dynamics}-, and \textbf{Co-Creative Gains}-linked evaluations.  They were intended to characterize methodological differences rather than identify substantive or causal effects. GEE accommodates correlated observations, allowing us to compare methodological characteristics across themes while accounting for papers that contributed observations to multiple themes~\citep{liang1986longitudinal}.

For each paper and each higher-order theme represented in that paper, we recorded whether the characteristic was present in evidence supporting at least one dimension belonging to that theme. Models clustered observations by paper and used a binomial distribution with logit link, an exchangeable working correlation structure, and robust sandwich standard errors.

The GEE analysis examined two evidence-source characteristics --- interaction-based evidence and artifact/performance-based evidence --- and six evaluation-timing categories: before task, during task, immediately after task, after task, follow-up/later, and multiple time points. Participant-reported evidence was summarized descriptively because its presence in all \textbf{System Affordances}-linked papers produced complete separation. Omnibus Wald tests were Holm-adjusted across the eight estimable characteristics~\cite{holm1979simple}; for significant omnibus tests, the three pairwise theme contrasts were Holm-adjusted within the corresponding characteristic. We report odds ratios, 95\% confidence intervals, and adjusted $p$-values.
Instrument provenance, recurring named instruments, reliability- and validity/credibility-related reporting, and claim-evidence alignment were summarized descriptively.

\section{Results}

\subsection{Overview of the CHI GenAI-Based CST Landscape}
\label{sec:chi-genai-cst-landscape}

\begin{figure*}[t]
\centering
\includegraphics[width=\textwidth]{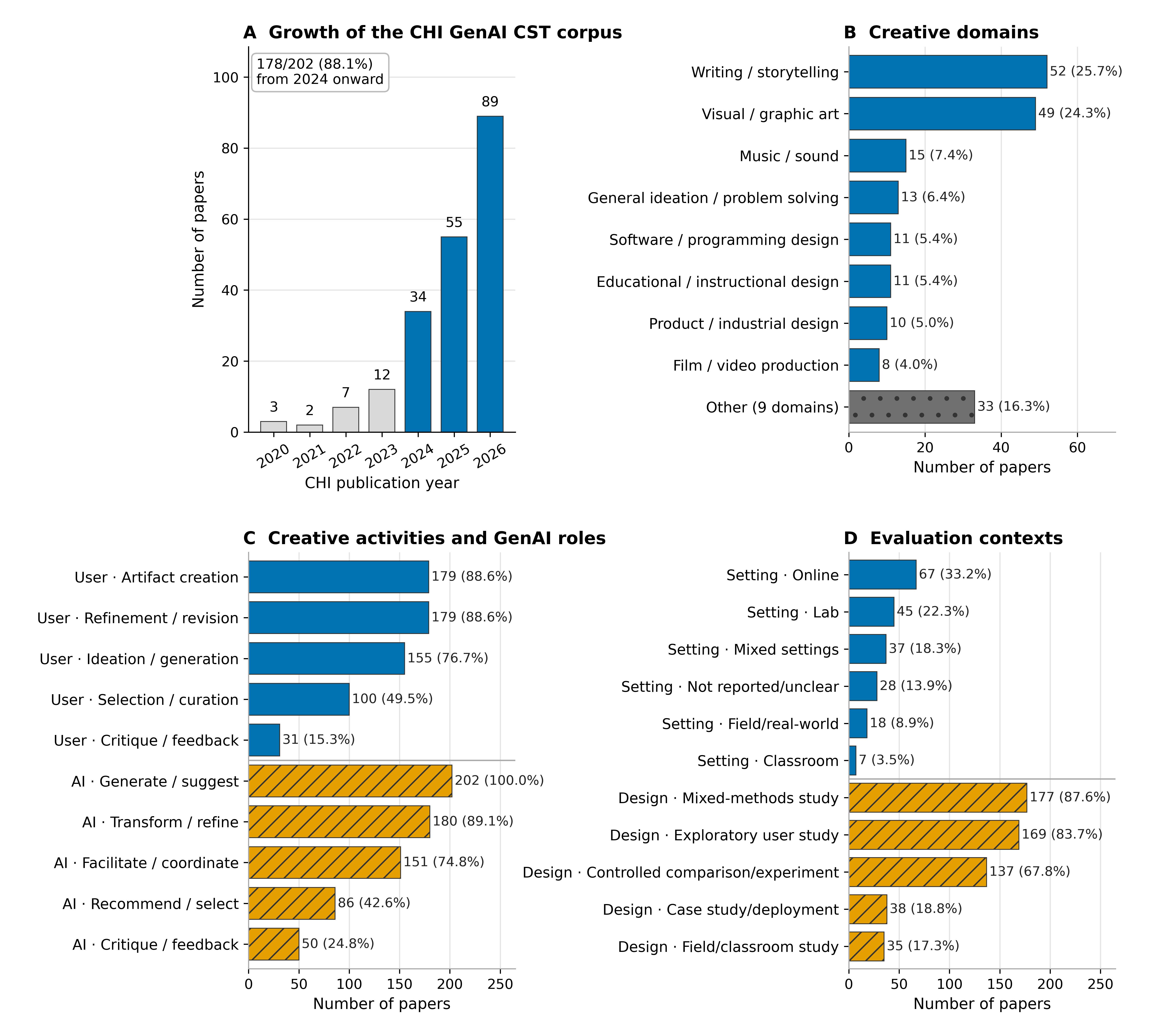}
\caption{
\textbf{Overview of the CHI GenAI-based creativity support tool (CST) landscape (\textit{N}=202).}
\textbf{(A) Corpus growth:} number of included papers by publication year.
\textbf{(B) Creative domains:} distribution of studies across creative application domains.
\textbf{(C) Creative activities and GenAI roles:} prevalence of user creative activities and GenAI contribution roles.
\textbf{(D) Evaluation contexts:} distribution of study settings and study designs.
Categories in Panel C and study-design categories in Panel D were coded non-mutually exclusively and may therefore sum to more than 100\%. Study-setting categories in Panel D were mutually exclusive.
}
\Description{Four bar charts describing the 202-paper corpus. Panel A shows included papers by CHI year: 3 in 2020, 2 in 2021, 7 in 2022, 12 in 2023, 34 in 2024, 55 in 2025, and 89 in 2026; 178 of 202 papers (88.1 percent) appeared from 2024 onward. Panel B shows creative domains: writing and storytelling 52 papers, visual and graphic art 49, music and sound 15, general ideation and problem solving 13, software and programming design 11, educational and instructional design 11, product and industrial design 10, film and video production 8, and nine other domains 33. Panel C shows user creative activities (artifact creation 179, refinement and revision 179, ideation and generation 155, selection and curation 100, critique and feedback 31) and GenAI roles (generate or suggest 202, transform or refine 180, facilitate or coordinate 151, recommend or select 86, critique or feedback 50). Panel D shows study settings (online 67, lab 45, mixed settings 37, not reported or unclear 28, field or real-world 18, classroom 7) and study designs (mixed methods 177, exploratory user study 169, controlled comparison or experiment 137, case study or deployment 38, field or classroom study 35).}
\label{fig:chi-genai-cst-landscape}
\end{figure*}

Figure~\ref{fig:chi-genai-cst-landscape} summarizes the 202 CHI papers included in our GenAI-based creativity support tool (CST) corpus.  The corpus is concentrated in the most recent CHI proceedings (Figure~\ref{fig:chi-genai-cst-landscape}A). Only 24 of the 202 papers were published between 2020 and 2023. The number of included papers then increased from 34 in 2024 to  55 in 2025 and  89 in 2026, such that 178 papers (88.1\%) appeared from 2024 onward.

Research attention was unevenly distributed across creative domains (Figure~\ref{fig:chi-genai-cst-landscape}B). Writing and storytelling (52 papers, 25.7\%) and visual and graphic art (49, 24.3\%) together accounted for exactly half of the corpus. The next largest individual domain, music and sound, accounted for 15 papers (7.4\%), with all other individual domains representing still smaller shares. The corpus thus spans diverse creative practices, from systems for writing and storytelling such as \textit{ABScribe}~\cite{Reza2024ABScribe} to systems for music and songwriting such as \textit{Amuse}~\cite{Kim2025Amuse}, but is disproportionately concentrated in textual and visual creation.  Section \ref{sec:evidence-profiles} repeats the main analyses without these domains.

The creative activities represented in the corpus were similarly concentrated (Figure~\ref{fig:chi-genai-cst-landscape}C). Artifact creation and refinement/revision each appeared in 179 papers (88.6\%), and ideation/generation appeared in 155 (76.7\%). Selection/curation was represented in 100 papers (49.5\%), whereas explicit critique/feedback appeared in 31 (15.3\%). Many systems supported several of these activities within the same creative workflow. For example, \textit{ABScribe} supported writers in generating alternatives, comparing and selecting among them, and revising developing text~\cite{Reza2024ABScribe}, while \textit{Amuse} incorporated generative assistance into an existing music-editing workflow to help songwriters develop musical material from multiple forms of inspiration~\cite{Kim2025Amuse}.

GenAI contribution roles followed a related pattern: generating or suggesting content appeared in all 202 papers (100\%), transformation or refinement in 180 (89.1\%), and facilitation or coordination in 151 (74.8\%). Recommendation or selection (86, 42.6\%) and critique or feedback (50, 24.8\%) were less common. These patterns show that GenAI participation typically extended beyond producing an initial output: systems commonly supported the continued development, transformation, and coordination of creative work, whereas explicit critique or feedback was comparatively less common.

Evaluation took place across a range of settings and study designs (Figure~\ref{fig:chi-genai-cst-landscape}D). Online studies were most common (67 papers, 33.2\%), followed by laboratory studies (45, 22.3\%) and studies spanning multiple settings (37, 18.3\%). Field or real-world studies (18, 8.9\%) and classroom studies (7, 3.5\%) were less frequent, while study setting was not reported or remained unclear in 28 papers (13.9\%). Mixed-methods studies (177, 87.6\%) and exploratory user studies (169, 83.7\%) were prevalent, and controlled comparisons or experiments appeared in 137 papers (67.8\%); case studies or deployments (38, 18.8\%) and field or classroom studies (35, 17.3\%) were comparatively less common.

These characteristics establish the empirical context of the corpus: a rapidly expanding literature concentrated in textual and visual domains, largely concerned with generating and refining creative material, and evaluated predominantly through online, laboratory, or mixed-setting studies. We next examine what aspects of human-AI co-creativity these studies evaluate.

\subsection{Evaluation Dimensions of GenAI-Based Creativity Support Tools}
\label{sec:evaluation-dimensions}

Across the 202 papers, we identified 1,741  claims and consolidated them into 12 recurring dimensions (Table~  \ref{tab:evaluation-dimensions}), following the procedure in Section \ref{sec:rq1-coding}. These 12 dimensions form the primary empirical taxonomy of what GenAI-based CST studies evaluate.

Table~\ref{tab:evaluation-dimensions} provides the definitions and prevalence of all 12   dimensions. Their paper-level prevalence ranged from 12.4\% to 88.1\%. \textit{Interaction quality, comprehensibility, and fit} was the most widely evaluated dimension (178 papers, 88.1\%), followed by \textit{creative output/performance} (169, 83.7\%), \textit{user agency/control} (146, 72.3\%), and \textit{exploration/ideation support} (134, 66.3\%). At the other end of the distribution, \textit{social, relational, cultural, and responsible impact} appeared in 36 papers (17.8\%), and \textit{adoption, acceptance, and future use} in 25 (12.4\%). The remaining six dimensions occurred in 55-99 papers (27.2-49.0\%). Thus, evaluation was broad but uneven: pragmatic interaction qualities, resulting creative work, and users' ability to steer or explore with the system were common targets, whereas broader social consequences and prospective future use received substantially less empirical attention.

\begin{table*}[!htbp]
  \centering

  \caption{\textbf{Twelve dimensions of GenAI-CST evaluation, grouped by theme.} Counts are claims / unique papers. The line under each name gives the dimension's origin: a starting code and the literature that informed it, or codes that emerged during coding, with related constructs marked ``cf.''}
  \Description{The twelve dimensions of GenAI-CST evaluation grouped by theme, with claims and unique papers, the dimension name with its origin (starting code and informing literature, or emerged during coding), and a definition. System Affordances: interaction quality, comprehensibility and fit (354 claims / 178 papers); user agency/control (167 / 146); exploration/ideation support (184 / 134); iteration/refinement/feedback support (101 / 86). Interactional Dynamics: collaboration and communication (117 / 84); ownership/authorship/attribution (84 / 62); system trustworthiness and reliance (82 / 72); experiential engagement and affect (82 / 55). Co-Creative Gains: creative output/performance (362 / 169); user creative capability and development (129 / 99); social, relational, cultural and responsible impact (54 / 36); adoption, acceptance and future use (25 / 25). Experiential engagement, social impact, and adoption emerged during coding; the others derive from starting codes informed by prior frameworks such as COFI and Karimi et al.}
  \label{tab:evaluation-dimensions}

  \setlength{\tabcolsep}{5pt}
  \renewcommand{\arraystretch}{1.16}
  \footnotesize

  \begin{tabular}{c|>{\raggedright\arraybackslash}p{0.30\linewidth}|>{\raggedright\arraybackslash}p{0.51\linewidth}}
    \hline
    \textbf{\textit{Claims / Papers}} &
    \textbf{\textit{Dimension}} &
    \textbf{\textit{Definition}} \\
    \hline\hline

    \multicolumn{3}{l}{
    \textit{\textbf{System Affordances: What does the system make available or support through its design?}}
    } \\
    \hline

    354 / 178 &
    Interaction quality, comprehensibility \& fit\newline \textit{\scriptsize starting code, informed by COFI~\cite{rezwana2023cofi}} &
    Evaluates the pragmatic quality and cost of interacting with and incorporating the AI into creative practice, including interaction effort, responsiveness, comprehensibility, predictability, and contextual or workflow fit. \\

    167 / 146 &
    User agency/control\newline \textit{\scriptsize starting code, informed by COFI~\cite{rezwana2023cofi}; cf.\ MOSAAIC~\cite{issak2025mosaaic}} &
    Evaluates users' decision authority over AI participation and contributions, including whether, when, and how the AI acts and the extent to which users can steer, constrain, select, modify, reject, or override its contributions. \\

    184 / 134 &
    Exploration/ideation support\newline \textit{\scriptsize starting code, informed by Karimi et~al.~\cite{karimi2018evaluating}} &
    Evaluates how the system supports opening, externalizing, expanding, comparing, or reframing possible ideas and creative directions before commitment to a particular direction. \\

    101 / 86 &
    Iteration/refinement/feedback support\newline \textit{\scriptsize starting code, informed by Karimi et~al.~\cite{karimi2018evaluating}} &
    Evaluates how the system supports assessing and progressively developing an idea or artifact that has already taken form through critique, feedback, diagnosis, correction, revision, repair, or transformation. \\

    \hline\hline

    \multicolumn{3}{l}{
    \textit{\textbf{Interactional Dynamics: What emerges through human--AI interaction?}}
    } \\
    \hline

    117 / 84 &
    Collaboration \& communication\newline \textit{\scriptsize starting code, informed by COFI~\cite{rezwana2023cofi}} &
    Evaluates how human and AI contributions are coordinated during co-creation, including role division, contribution and initiative balance, shared focus and awareness, and the exchange of information or intent. \\

    84 / 62 &
    Ownership/authorship/attribution\newline \textit{\scriptsize two review-specific starting codes merged; cf.\ Draxler et~al.~\cite{draxler2024ghostwriter}, Epstein et~al.~\cite{epstein2023art}} &
    Evaluates how authorship, ownership, contribution source or provenance, responsibility, and credit are perceived or assigned across human and AI contributions. \\

    82 / 72 &
    System trustworthiness \& reliance\newline \textit{\scriptsize review-specific starting code; cf.\ Lee and See~\cite{lee2004trust}} &
    Evaluates the actual or perceived dependability and capability of AI contributions together with how users verify them and calibrate trust and reliance during co-creation. \\

    82 / 55 &
    Experiential engagement \& affect\newline \textit{\scriptsize emerged in coding; cf.\ user engagement~\cite{obrien2008engagement}} &
    Evaluates users' subjective and affective experience while co-creating with the system, including engagement, enjoyment, immersion, motivation, satisfaction, frustration, stress, and related felt responses. \\

    \hline\hline

    \multicolumn{3}{l}{
    \textit{\textbf{Co-Creative Gains: What results from or is carried forward from co-creation?}}
    } \\
    \hline

    362 / 169 &
    Creative output/performance\newline \textit{\scriptsize two starting codes merged, informed by Runco and Jaeger~\cite{runco2012standard}} &
    Evaluates characteristics or performance of the resulting creative work or task outcome, including quality, novelty, diversity, fidelity, feasibility, quantity, productivity, completion, and effectiveness. \\

    129 / 99 &
    User creative capability \& development\newline \textit{\scriptsize starting code, informed by Karimi et~al.~\cite{karimi2018evaluating}} &
    Evaluates changes in creators' transferable creative or domain capabilities, including confidence, self-efficacy, knowledge, understanding, reflective reasoning, learning, skill development, or skill erosion. \\

    54 / 36 &
    Social, relational, cultural \& responsible impact\newline \textit{\scriptsize emerged in coding} &
    Evaluates interpersonal, social, cultural, ethical, accessibility, representation, fairness, governance, and related consequences of GenAI-supported creative practice that extend beyond the individual's immediate task or artifact. \\

    25 / 25 &
    Adoption, acceptance \& future use\newline \textit{\scriptsize emerged in coding; cf.\ technology acceptance~\cite{davis1989perceived}} &
    Evaluates prospective acceptance and integration of the system into future practice, including intention to reuse, preference, anticipated applicability or value, and compatibility with future workflows. \\

    \hline
  \end{tabular}

\end{table*}

\begin{figure*}[t]

\centering

\includegraphics[width=\textwidth]{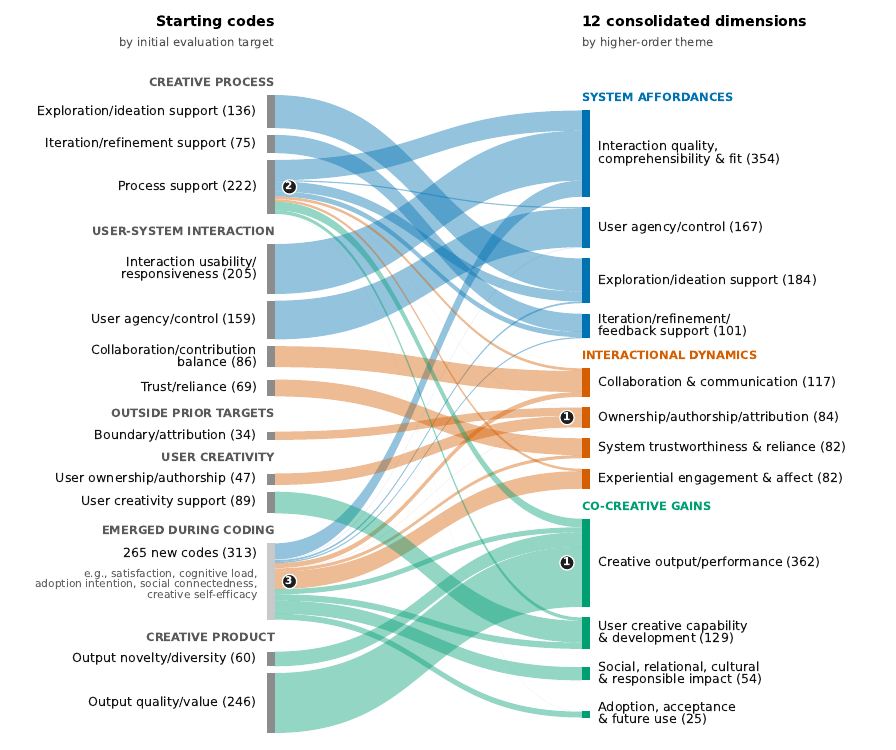}
\caption{\textbf{From starting codes to the 12 dimensions.} Bands run from the starting codes (left, grouped by the evaluation target of Karimi et al. \cite{karimi2018evaluating} under which most of their claims fell) and from codes that emerged during coding to the 12 dimensions (right, grouped by theme); band width shows the number of claims. (1) Two pairs of starting codes merged. (2) Process support was dissolved and its claims reassigned. Before it was dissolved, 18 claims from emergent codes had been merged into it, giving the 240 claims in Section~\ref{sec:rq1-coding}. (3) Three dimensions formed only from emergent codes. Because each starting code is grouped by its most common target, group totals differ slightly from those in Section~\ref{sec:evaluation-dimensions}.}
\Description{An alluvial diagram from starting codes to the 12 dimensions. On the left are the 12 starting codes, grouped by the evaluation target under which most of their claims were coded (creative process, user-system interaction, outside prior targets, user creativity, creative product), and a block of 265 codes that emerged during coding. On the right are the 12 final dimensions, grouped into the themes System Affordances, Interactional Dynamics, and Co-Creative Gains. Band width is proportional to the number of claims. Most starting codes carry over to a single dimension; two pairs of starting codes merge; process support (222 claims, 240 after 18 claims from emergent codes were merged into it) is redistributed across ten dimensions; and three dimensions (experiential engagement, social impact, adoption) form only from emergent codes.}
\label{fig:dimension-transition}
\end{figure*}

\paragraph{From starting codes to dimensions.}
 Figure \ref{fig:dimension-transition} traces how the starting codes became the 12 dimensions. Most starting codes carried over to a single dimension, but the evaluation targets did not. Of the 327 claims coded under the creative-product target, including those with new codes, 96.6\% became \textit{creative output/performance}; of the 596 under the user-system interaction target, 90.3\% spread across four dimensions: \textit{interaction quality, comprehensibility, and fit} (41.4\%), \textit{user agency/control} (25.2\%), \textit{system trustworthiness and reliance} (12.4\%), and \textit{collaboration and communication} (11.2\%). Three dimensions, experiential engagement, social impact, and adoption, formed only from new codes.

\paragraph{Higher-order organization of the consolidated dimensions.}
  Grouping the dimensions by what the evaluated property belongs to (Section \ref{sec:rq1-coding}) yielded three higher-order themes: \textbf{System Affordances}, what the system's design makes available; \textbf{Interactional Dynamics}, how people and AI work together and experience the collaboration; and \textbf{Co-Creative Gains}, what co-creation produces for the work, the person, or others.

This organization does not imply that properties grouped under different themes are conceptually independent or cannot influence one another. The grouping rule is the primary property asserted by the evaluative claim, not every possible implication of that property. For example, comprehensibility is located under \textbf{System Affordances} when a study evaluates whether users can understand or predict system behavior; when the evaluative question concerns whether such understanding supports verification or calibrated reliance, the relevant property is captured under \textit{system trustworthiness and reliance} within \textbf{Interactional Dynamics}.

\paragraph{Co-occurrence across higher-order themes.}
The three themes frequently co-occurred within individual studies, consistent with their role as  groupings of evaluative properties rather than mutually exclusive study categories. Papers evaluated a median of six unique dimensions (range: 2-10), and 149 of the 202 papers (73.8\%) included at least one evaluation dimension from all three themes. A further 50 papers (24.8\%) included dimensions from exactly two themes, while only three (1.5\%) included dimensions from a single theme.  Theme-level counts below therefore describe different evaluative targets represented within papers rather than distinct categories of papers.

\subsubsection{\textbf{System Affordances: What the System Makes Available Through Design}}
\label{sec:system-affordances}

\textbf{System Affordances} comprised 806 of the 1,741  claims (46.3\%) and appeared in 195 of 202 papers (96.5\%). The theme comprises \textit{interaction quality, comprehensibility, and fit}; \textit{user agency/\allowbreak{}control}; \textit{exploration/\allowbreak{}ideation support}; and \textit{iteration/\allowbreak{}refinement/\allowbreak{}feedback support} (Table~\ref{tab:evaluation-dimensions}). Together, these dimensions distinguish the quality and comprehensibility of interacting with the system, users' authority over AI participation, and the support provided for opening versus developing creative directions.

One boundary within \textbf{System Affordances} concerns whether the system helps users open new creative possibilities or develop work that has already taken form. For example, \textit{AngleKindling}~\cite{petridis2023anglekindling} was evaluated on how generated journalistic story angles surfaced previously unconsidered implications and prompted additional questions and possible directions, illustrating \textit{exploration/\allowbreak{}ideation support}. By contrast, \textit{Writor} (S115)~\cite{liu2026crafting} was evaluated on how feedback, goal setting, and questioning supported reflection and revision of writing already in development, illustrating \textit{iteration/\allowbreak{}refinement/\allowbreak{}feedback support}. A separate boundary distinguishes whether interaction is usable and comprehensible from whether users retain authority over AI participation and contributions.  \textit{User agency/\allowbreak{}control} concerns users' control over AI contributions, such as whether they can steer, constrain, or reject them. It belongs to \textbf{System Affordances} because the design sets this control, even when a claim concerns how users exercised it; how initiative is divided between user and AI falls under \textit{collaboration and communication} (Section \ref{sec:interactional-dynamics}).

\subsubsection{\textbf{Interactional Dynamics: What Emerges Through Human-AI Interaction}}
\label{sec:interactional-dynamics}

\textbf{Interactional Dynamics} comprised 365  claims (21.0\%) and appeared in 166 papers (82.2\%). The theme comprises \textit{collaboration and communication}; \textit{ownership/\allowbreak{}authorship/\allowbreak{}attribution}; \textit{system trustworthiness and reliance}; and \textit{experiential engagement and affect}. Together, these dimensions distinguish how human and AI contributions are coordinated and attributed, whether AI contributions are considered dependable enough to verify or rely upon, and how co-creation is subjectively experienced.

A key boundary within \textbf{Interactional Dynamics} is the distinction between coordinating contributions and attributing them. For example, \textit{Codellaborator}~\cite{pu2025assistance} was evaluated on how different levels of AI initiative shaped turn-taking, division of work, and contribution balance between programmers and the AI, illustrating coordination during co-creation. \textit{The AI Memory Gap}~\cite{zindulka2026memory}, by contrast, evaluated participants' ability and confidence in attributing ideas and elaborations to themselves or to AI, illustrating how contribution source is identified and attributed. \textit{Ownership/authorship/attribution }belongs to this theme rather than \textbf{Co-Creative Gains} because these claims concern how people   relate to their own  and the AI's contributions during co-creation, rather than   a result of co-creation for the work or the person.

These contribution-oriented questions are distinct from whether users consider AI behavior dependable enough to verify or rely upon and from how the interaction is experienced affectively. These dimensions may influence one another, but they represent different evaluative properties and were coded according to the claim being made.

\subsubsection{\textbf{Co-Creative Gains: What Results from or Is Carried Forward from Co-Creation}}
\label{sec:co-creative-gains}

\textbf{Co-Creative Gains} comprised 570  claims (32.7\%) and appeared in 189 papers (93.6\%). The theme comprises outcomes concerning the resulting creative work, the creator's capability and development, broader social or responsible consequences, and anticipated future  use, whether positive, negative, or mixed (Table~\ref{tab:evaluation-dimensions}).

One distinction within \textbf{Co-Creative Gains} concerns the level at which the consequence is located. For example, \textit{EarlyArchi}~\cite{li2026creativity} evaluated architects' professional knowledge, learning motivation, and practical skills, illustrating \textit{user creative capability and development}. By contrast, \textit{Culture Link}~\cite{song2026ambiguous} evaluated cultural identity transmission and generational negotiation through family storytelling, illustrating \textit{social, relational, cultural, and responsible impact} beyond the individual creator and immediate artifact.

These differ in turn from evaluations of the creative artifact itself and from prospective adoption, which concerns whether participants anticipate incorporating the system into future activity rather than whether such use has already occurred.

\subsection{Evaluation Methods and Evidence for GenAI-Based Creativity Support Tools}
\label{sec:methods-evidence}
\label{sec:evaluation-methods}

We next examined how the 12 evaluation dimensions were made empirically observable through evidence sources, instruments, evaluation timing, and analysis procedures. Across the 202 papers, we identified 1,216 distinct evidence sources linked to the 1,741  claims.  As defined in Section~  \ref{sec:rq2-coding}, evidence type follows the empirical object observed rather than the instrument. Accordingly, participant-reported evidence may be generated through interviews or scales; interaction-based evidence through observation protocols, think-aloud procedures, or log-derived measures; and artifact/performance-based evidence through computational metrics, task-outcome measures, or human rating rubrics. A single evidence source could support more than one evaluation dimension, so dimension- and theme-linked source counts are non-exclusive.

\paragraph{Overall evidence landscape.}
Participant-reported evidence constituted the largest component of the evidence base, accounting for 728 of the 1,216 sources (59.9\%). Interaction-based evidence accounted for 310 sources (25.5\%), and artifact/performance-based evidence for 178 (14.6\%). At the paper level, participant-reported evidence appeared in all 202 studies, compared with interaction-based evidence in 175 papers and artifact/performance-based evidence in 89. Thus, participant accounts formed a common evidentiary layer across the corpus, while observation of enacted interaction and direct assessment of artifacts or performance provided additional evidence in smaller subsets of studies. Participants provided 884 evidence sources (72.7\%), researchers or coders 163 (13.4\%), systems or computational assessments 100 (8.2\%), and experts 52 (4.3\%). The remaining 17 involved crowd or novice raters, mixed roles, or an unclear role.

The elicitation instruments reflected this distribution. Interview or open-ended prompts appeared in 192 papers (95.0\%;  304 sources), and scales/items in 159 (78.7\%; 382 sources). Instruments used to capture interaction included observation/coding protocols (116 papers, 57.4\%; 140 sources), log-derived metrics (96, 47.5\%; 101 sources), and think-aloud protocols (59, 29.2\%; 62 sources). Rating/ranking rubrics appeared in 64 papers (31.7\%; 93 sources), computational metrics in 50 (24.8\%; 82 sources), and task-outcome metrics in 44 (21.8\%; 51 sources). Rating/ranking rubrics could support different evidence types depending on what was rated; for example, participant ratings of experience constituted participant-reported evidence, whereas independent ratings of resulting artifacts constituted artifact/performance-based evidence.

Evidence collection was also concentrated around interaction with the system. Of the 1,216 evidence sources, 619 (50.9\%) were collected immediately after the task, 346 (28.5\%) during the task, 103 (8.5\%) involved multiple time points, and 53 (4.4\%) were collected at follow-up or later. The remaining 95 sources (7.8\%) were  collected before or after the task, were coded  with two timings,  or had no applicable or reported timing. The evidence base primarily captures co-creation as it occurs or immediately afterward, with  little evidence about whether evaluated properties  persist  or change after the  study. Timing also differed by evidence type: most interaction-based sources were collected during the task (83.2\%) and most participant reports immediately afterward (72.8\%); of the 53 follow-up sources, 35 were participant reports and only two were interaction-based.

\begin{figure*}[t]

\centering

\includegraphics[width=\textwidth]{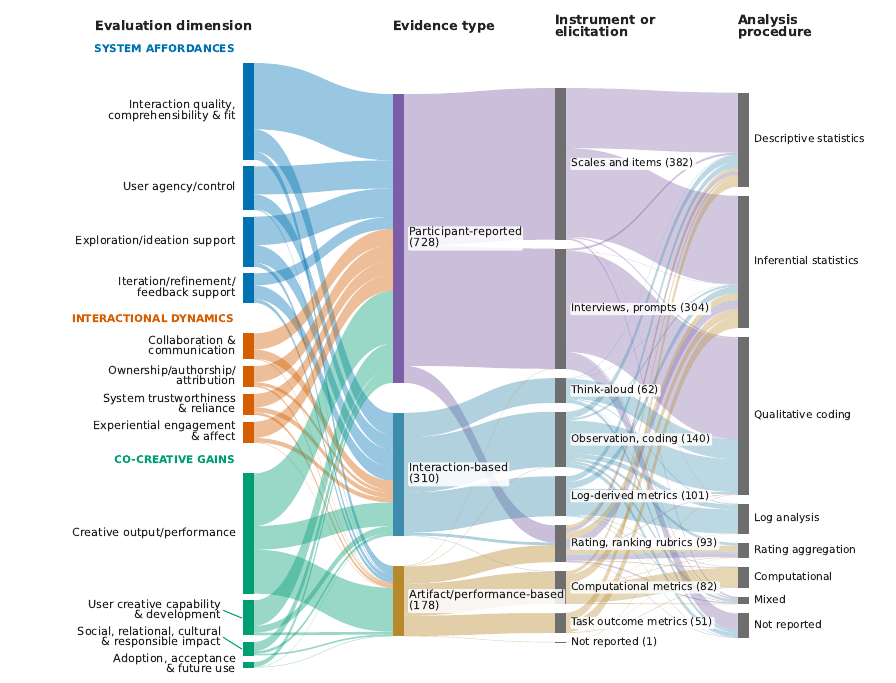}
\caption{\textbf{Evidence pathways used to evaluate human-AI co-creativity.} Bands run from the 12 dimensions (grouped by theme) through the three evidence types and the instruments to the analysis procedures. Band width shows evidence sources: each of the 1,216 sources has weight 1, split equally when it is linked to several dimensions or analysis procedures. Numbers in parentheses count evidence sources.}
\Description{An alluvial diagram connecting the 12 evaluation dimensions, grouped by theme, to three evidence types (participant-reported, interaction-based, artifact/performance-based), then to instruments and analysis procedures. Each of the 1,216 evidence sources has weight 1, split equally when a source is linked to several dimensions or analysis procedures, so band width shows allocated evidence-source weight. Participant-reported evidence forms the largest pathway across nearly all dimensions and flows mainly through interviews and scales into qualitative and quantitative analysis; interaction-based evidence is most visible for System Affordances dimensions and flows through observation or coding protocols, log-derived metrics, and think-aloud procedures; artifact/performance-based evidence is concentrated in creative output/performance and flows through rating rubrics, computational metrics, and task-outcome measures.}
\label{fig:evidence-flow}
\end{figure*}

The corresponding analysis procedures also combined qualitative and quantitative approaches. Qualitative coding or thematic analysis appeared in 176 papers (87.1\%), inferential quantitative analysis in 130 (64.4\%), descriptive quantitative analysis in 129 (63.9\%), and interaction/log analysis in 99 (49.0\%). Computational analysis appeared in 49 papers (24.3\%), while rating aggregation or reliability analysis appeared in 43 (21.3\%). Figure~\ref{fig:evidence-flow} summarizes the relationships among the 12 evaluation dimensions, the three  evidence types, their elicitation instruments, and subsequent analysis procedures.

Three broad pathways are visible in Figure~\ref{fig:evidence-flow}. First, participant-reported evidence spans nearly all evaluation dimensions and flows primarily through interviews/open-ended prompts and scales/items into qualitative and quantitative analysis. Second, interaction-based evidence is especially visible among dimensions concerned with \textbf{System Affordances} and is generated principally through observation/coding, log-derived measures, and think-aloud procedures. Third, artifact/performance-based evidence is much narrower and is concentrated particularly in \textit{creative output/performance}, where rating rubrics, computational metrics, and task-outcome measures provide direct observations of the resulting work. These pathways indicate that the three evidence types are not interchangeable methodological alternatives: they make different parts of co-creative activity empirically accessible.

\subsubsection{\textbf{Evidence Profiles Across Evaluation Dimensions}}
\label{sec:evidence-profiles}

The corpus-level distributions establish the overall methodological context but do not show whether different dimensions of co-creativity were supported by the same forms of evidence. We therefore examined evidence profiles across the 12 dimensions and their \textbf{System Affordances}, \textbf{Interactional Dynamics}, and \textbf{Co-Creative Gains} themes.  Percentages are calculated at the paper level within each dimension or theme (Section~\ref{sec:analysis}).

We used the paper-clustered marginal logistic GEE analysis described in Section~\ref{sec:analysis} to assess whether the three themes showed systematically different evidence and timing profiles.

Participant-reported evidence was not modeled because its near-universal prevalence, including its occurrence in all 195 \textbf{System Affordances}-linked papers, provided insufficient variation for a meaningful theme-level comparison. Descriptively, participant-reported evidence appeared in 195 of 195 \textbf{System Affordances}-linked papers (100.0\%), 161 of 166 \textbf{Interactional Dynamics}-linked papers (97.0\%), and 182 of 189 \textbf{Co-Creative Gains}-linked papers (96.3\%). The principal differences across themes therefore concerned what additional empirical evidence accompanied participant reports --- the interaction-based evidence and the artifact/performance-based evidence.

\paragraph{Theme-level evidence differences.}
Interaction-based evidence was most prevalent for \textbf{System Affordances}, appearing in 160 of 195 linked papers (82.1\%), compared with 103 of 166 \textbf{Interactional Dynamics}-linked papers (62.0\%) and 128 of 189 \textbf{Co-Creative Gains}-linked papers (67.7\%). The omnibus GEE confirmed differentiation across themes ($\chi^2(2)=31.33$, Holm-adjusted $p<.001$): \textbf{System Affordances} was more likely to include interaction-based evidence than \textbf{Interactional Dynamics} (OR = 2.86, 95\% CI [1.96, 4.19], adjusted $p<.001$) or \textbf{Co-Creative Gains} (OR = 2.15, 95\% CI [1.49, 3.10], adjusted $p<.001$), while the latter two did not differ after correction.

Artifact/performance-based evidence showed the reverse pattern, appearing in 79 of 189 \textbf{Co-Creative Gains}-linked papers (41.8\%), 41 of 195 \textbf{System Affordances}-linked papers (21.0\%), and only 12 of 166 \textbf{Interactional Dynamics}-linked papers (7.2\%). The omnibus difference was significant ($\chi^2(2)=70.04$, Holm-adjusted $p<.001$), with all three pairwise contrasts remaining significant after correction (ORs = 2.64--8.39).

   The direction of these differences is expected: properties that play out as people use the system are easier to observe in interaction, and properties of the resulting work are easier to observe in the work itself. Relationships between people and AI are an exception: they also play out in use, but studies more often asked participants how they experienced them, usually afterward. The three themes thus differ not only in what they evaluate but also in the evidence they typically draw on.

Evaluation timing showed a related but more limited pattern. During-task evaluation appeared in 165 of 195 \textbf{System Affordances}-linked papers (84.6\%), compared with 107 of 166 \textbf{Interactional Dynamics}-linked papers (64.5\%) and 130 of 189 \textbf{Co-Creative Gains}-linked papers (68.8\%). The omnibus difference was significant ($\chi^2(2)=30.51$, Holm-adjusted $p<.001$), with \textbf{System Affordances} more likely to include during-task evaluation than either of the other themes. Immediately-after-task evaluation also differed across themes ($\chi^2(2)=17.18$, Holm-adjusted $p=.001$), whereas no statistically reliable theme-level differences remained after correction for before-task, after-task, follow-up/later, or multiple-time-point evaluation. Together with the low overall prevalence of follow-up evidence, these results show that differences across themes occur primarily within an evidence base concentrated around the immediate co-creative encounter.

To check whether these associations depended on the two largest domains or on earlier generations of generative systems, we repeated the analyses on three subsets: excluding writing and storytelling papers (150 papers remaining), excluding visual and graphic art papers (153), and including only papers published from 2024 onward (178). In all three, \textbf{System Affordances} remained more likely to include interaction-based evidence and during-task evaluation, and \textbf{Co-Creative Gains} remained more likely to include artifact/performance-based evidence.

Table~\ref{tab:evidence-by-dimension} complements these paper-level patterns by counting the evidence types linked to each claim. Across all claims, 42.7\% rested on participant reports alone, 48.1\% combined two or more evidence types, and only 2.1\% drew on all three.

\paragraph{\textbf{System Affordances}: interaction evidence accompanies evaluation of system use.}
The higher theme-level prevalence of interaction-based evidence was visible across all four \textbf{System Affordances} dimensions. Interaction-based evidence appeared in 111 of 178 papers (62.4\%) evaluating \textit{interaction quality, comprehensibility, and fit}; 85 of 146 (58.2\%) evaluating \textit{user agency/control}; 89 of 134 (66.4\%) evaluating \textit{exploration/ideation support}; and 65 of 86 (75.6\%) evaluating \textit{iteration/refinement/feedback support}.

Across these dimensions, interaction evidence was generated through observation/coding protocols, log-derived metrics, and think-aloud procedures, often alongside participant reports. This combination allowed studies to distinguish what participants said about system support from what they demonstrably did while responding to suggestions, changing direction, or revising developing work. At the claim level, participant reports alone supported 18.8\% of claims about \textit{iteration/refinement/feedback support}, 43.1\% about \textit{user agency/control}, and 48.9\% about \textit{interaction quality, comprehensibility, and fit}.

\paragraph{\textbf{Interactional Dynamics}: participant reports supplemented by interaction evidence.}
Participant-reported evidence was similarly widespread across the four \textbf{Interactional Dynamics} dimensions, while artifact/performance-based evidence remained comparatively uncommon. \textit{Collaboration and communication} showed the greatest use of interaction-based evidence within the theme, appearing in 50 of 84 papers (59.5\%). Interaction-based evidence also appeared in 28 of 62 papers (45.2\%) evaluating \textit{ownership/authorship/attribution}, 31 of 72 (43.1\%) evaluating \textit{system trustworthiness and reliance}, and 26 of 55 (47.3\%) evaluating \textit{experiential engagement and affect}.

The distinction within the theme is informative: \textit{collaboration and communication} was relatively amenable to observing coordination, turn-taking, and contribution patterns directly, whereas  \textit{ownership/\allowbreak{}authorship/\allowbreak{}attribution}, \textit{system trustworthiness and reliance}, and experiential engagement and affect were more often accessed through participants' judgments and accounts. Artifact/\allowbreak{}performance evidence was uncommon across all four dimensions, reflecting that these evaluative properties were generally located in the enacted or experienced relationship rather than in the resulting creative artifact. At the claim level, participant reports alone supported 62.2\% of claims about experiential engagement, 56.0\% about ownership, and 48.8\% about trust and reliance, whereas claims about ownership or agency almost never rested on artifact evidence alone (3 of 251).

\paragraph{\textbf{Co-Creative Gains}: artifact/performance evidence is concentrated in creative-output evaluation.}
\textbf{Co-Creative Gains} had the highest theme-level prevalence of artifact/\allowbreak{}performance-based evidence, but this pattern was concentrated primarily in \textit{creative output/\allowbreak{}performance}. Artifact/\allowbreak{}performance-based evidence appeared in 76 of the 169 papers (45.0\%) evaluating \textit{creative output/\allowbreak{}performance} and in 39.2\% of its claims. Such evidence was generated through computational metrics, independent rating/\allowbreak{}ranking rubrics, and task-outcome measures alongside participant-reported evaluations of the resulting work.

The other \textbf{Co-Creative Gains} dimensions showed substantially lower use of artifact/performance-based evidence. It appeared in 9 of 99 papers (9.1\%) evaluating \textit{user creative capability and development}, 2 of 36 (5.6\%) evaluating \textit{social, relational, cultural, and responsible impact}, and 1 of 25 (4.0\%) evaluating \textit{adoption, acceptance, and future use}. \textit{User creative capability and development} was instead supported by participant-reported evidence in 97 of 99 papers (98.0\%), which alone supported 55.8\% of its claims, commonly elicited through interviews and scales concerning learning, confidence, knowledge, or perceived ability.

\textit{Adoption, acceptance, and future use} showed a similarly participant-reported profile, with such evidence appearing in 24 of 25 papers (96.0\%) and alone supporting 88.0\% of its claims. Its timing further distinguished anticipated from observed future use: 27 of the 37 evidence sources linked to this dimension (73.0\%) were collected immediately after the task, whereas only two (5.4\%) were collected at follow-up or later. Thus, the theme-level association between \textbf{Co-Creative Gains} and artifact/\allowbreak{}performance evidence is driven largely by evaluation of creative outputs rather than by the theme as a whole. Claims about user development and future adoption were supported primarily by what participants reported. The adoption dimension captured anticipated use. Few sources tracked subsequent use.

\begin{table*}[t]

\centering
\caption{\textbf{Evidence types linked to each claim, by dimension.} Percentages are of claims. The first three columns give the share of claims linked to at least one source of each evidence type; because a claim can draw on several types, they do not sum to 100. The last two columns give the share of claims supported by participant-reported evidence alone and by two or more evidence types. Shares are per claim and therefore differ from the paper-level percentages in the text.}
\Description{Evidence types linked to each claim, by dimension, as percentages of claims, with columns for any participant-reported, any interaction-based, any artifact/performance-based evidence, participant-reported only, and two or more types. Across all 1,741 claims: 89.9, 47.3, 13.0, 42.7, and 48.1 percent. Participant reports alone supported the largest shares of claims about adoption (88.0 percent), experiential engagement (62.2), ownership (56.0), and user creative capability (55.8), and the smallest share for iteration/refinement/feedback support (18.8), which most often combined evidence types (73.3). Artifact/performance-based evidence was linked mainly to creative output/performance (39.2 percent of its claims) and rarely to other dimensions (1.2 to 11.0 percent).}
\label{tab:evidence-by-dimension}
\setlength{\tabcolsep}{3pt}
\renewcommand{\arraystretch}{1.16}
\small
\begin{tabular}{c|>{\raggedright\arraybackslash}p{0.28\linewidth}|>{\centering\arraybackslash}p{0.103\linewidth}|>{\centering\arraybackslash}p{0.103\linewidth}|>{\centering\arraybackslash}p{0.125\linewidth}|>{\centering\arraybackslash}p{0.103\linewidth}|>{\centering\arraybackslash}p{0.103\linewidth}}
\hline
\textbf{\textit{Claims}} & \textbf{\textit{Dimension}} & \textbf{\textit{Any Participant-reported}} & \textbf{\textit{Any Interaction-based}} & \textbf{\textit{Any Artifact/ Performance-based}} & \textbf{\textit{Participant-reported only}} & \textbf{\textit{Two or more types}} \\
\hline\hline
\multicolumn{7}{l}{\textit{\textbf{System Affordances}}} \\
\hline
354 & Interaction quality, comprehensibility \& fit & 94.4 & 46.3 & 7.1 & 48.9 & 46.0 \\
167 & User agency/control & 97.6 & 56.3 & 2.4 & 43.1 & 54.5 \\
184 & Exploration/ideation support & 96.2 & 62.5 & 7.1 & 32.6 & 63.6 \\
101 & Iteration/refinement/feedback support & 91.1 & 73.3 & 10.9 & 18.8 & 73.3 \\
\hline\hline
\multicolumn{7}{l}{\textit{\textbf{Interactional Dynamics}}} \\
\hline
117 & Collaboration \& communication & 92.3 & 59.8 & 1.7 & 39.3 & 53.0 \\
84 & Ownership/authorship/attribution & 96.4 & 38.1 & 6.0 & 56.0 & 40.5 \\
82 & System trustworthiness \& reliance & 87.8 & 41.5 & 11.0 & 48.8 & 39.0 \\
82 & Experiential engagement \& affect & 93.9 & 36.6 & 1.2 & 62.2 & 31.7 \\
\hline\hline
\multicolumn{7}{l}{\textit{\textbf{Co-Creative Gains}}} \\
\hline
362 & Creative output/performance & 72.1 & 37.0 & 39.2 & 31.8 & 43.4 \\
129 & User creative capability \& development & 96.1 & 38.8 & 7.8 & 55.8 & 41.1 \\
54 & Social, relational, cultural \& responsible impact & 96.3 & 44.4 & 7.4 & 48.1 & 48.1 \\
25 & Adoption, acceptance \& future use & 96.0 & 8.0 & 4.0 & 88.0 & 8.0 \\
\hline\hline
\textbf{1,741} & \textbf{All claims} & \textbf{89.9} & \textbf{47.3} & \textbf{13.0} & \textbf{42.7} & \textbf{48.1} \\
\hline
\end{tabular}
\end{table*}

\subsubsection{\textbf{Measurement and Reporting Characteristics}}
\label{sec:measurement-reporting}

We  next examined how evaluation instruments and their methodological support were documented. These characteristics address a different question from claim-evidence alignment: even when an evidence source directly addresses an evaluative claim, comparison across studies also depends on whether its operationalization and measurement lineage are sufficiently traceable. Rather than combining these characteristics into an overall quality score, we report instrument provenance and reliability- and validity/credibility-related evidence separately.

Instrument provenance showed substantial reliance on study-specific measurement.  Study-specific instruments accounted for 826 of the 1,216 evidence sources (67.9\%), compared with 190 adapted instruments (15.6\%) and 123 existing instruments (10.1\%); the remaining 77 sources (6.3\%) had other, mixed, unclear, or unreported provenance. Interview guides and observation protocols are study-specific by nature, and many scales were as well: of the 382 scales and item sets, only 86 (22.5\%) were used as published, 144 (37.7\%) were adapted, and 152 (39.8\%) were study-specific.

Despite this overall reliance on study-specific measurement, several named instrument families recurred across the corpus. Counting the instrument names recorded during coding, including adapted and derived versions, the most frequently recurring families were NASA-TLX (41 papers; 41 evidence sources), the Creativity Support Index (CSI; 34 papers; 36 sources), the System Usability Scale (SUS; 24 papers; 25 sources), Technology Acceptance Model measures (TAM/\allowbreak{}TAM3; 7 papers; 9 sources), and the User Experience Questionnaire (UEQ; 4 papers; 4 sources). Their use was also dimension-specific: NASA-TLX and SUS were concentrated particularly in \textit{interaction quality, comprehensibility, and fit}, whereas CSI was used across a broader set of dimensions including \textit{exploration/\allowbreak{}ideation support}, \textit{user creative capability and development}, \textit{creative output/\allowbreak{}performance}, and \textit{experiential engagement and affect}. This pattern identifies a small number of shared measurement anchors within an otherwise predominantly study-specific evidence base.

Reliability-related evidence was frequently absent from the reporting. Of the 1,148 evidence sources for which reliability assessment was applicable (Section~  \ref{sec:rq2-coding}), 795 (69.3\%) had no reliability-related evidence reported. Validity- or credibility-related evidence was coded as not reported for 323 of the 1,216 evidence sources (26.6\%). These results characterize the reporting accompanying the coded evidence sources rather than indicating that an unreported property was necessarily absent from the underlying study.

Taken together, instrument provenance and reporting show a tension between local methodological flexibility and cross-study traceability: much of the evidence base relies on study-specific operationalizations, while a smaller set of recurring instruments provides points of measurement continuity across studies. Reliability-related evidence was nevertheless often unreported, and validity- or credibility-related support was documented unevenly.

\subsubsection{\texorpdfstring{\textbf{Claim-Evidence Alignment}}{Claim-Evidence Alignment}}
\label{sec:alignment}
We separately examined whether the evidence  linked to  each claim  addressed it. Across the 1,741  claims, 1,529 (87.8\%) were coded as directly aligned and 212 (12.2\%) as partially aligned.
Direct alignment was not identical across dimensions. It ranged from 77.8\% to 96.6\% across the 12 dimensions. Higher direct-alignment rates occurred for \textit{collaboration and communication} (113/117, 96.6\%), \textit{user agency/\allowbreak{}control} (158/167, 94.6\%), and \textit{iteration/\allowbreak{}refinement/\allowbreak{}feedback support} (94/101, 93.1\%). Lower rates occurred for \textit{system trustworthiness and reliance} (66/82, 80.5\%), \textit{user creative capability and development} (103/129, 79.8\%), and \textit{social, relational, cultural, and responsible impact} (42/54, 77.8\%). These differences are reported descriptively rather than as inferential comparisons. Alignment also varied with the evidence linked to a claim. Report-only claims were mostly coded as directly aligned (665 of 743), including those about agency, ownership, and trust and reliance (141 of 159).  Adding evidence types did not make alignment more direct: overall, claims combining evidence types were directly aligned about as often as single-type claims (87.6\% vs. 88.1\%), and in experiential engagement and user creative capability less often (69.2\% vs. 89.3\%; 73.6\% vs. 84.2\%). Claims supported only by interaction evidence had the lowest direct alignment of any combination (46 of 64, 71.9\%).

 Taken together, the results differ within and across studies. Within studies, most claims had directly relevant evidence, in part because many claims concerned perceptions. Across studies, the predominance of study-specific instruments and uneven reporting of measurement support make it hard to determine when similarly named evaluations are comparable.
\section{Discussion}

     The results show what GenAI-CST studies at CHI evaluate, what evidence they use, and how well that evidence fits each claim. We discuss them through three questions about a claim. What property does it assert? Does its evidence support it? Can it be compared with claims in other studies? The 12 dimensions help answer the first question. The alignment findings answer the second and lead to a workflow for checking each claim. Applied across studies, the same workflow answers the third. We end with the limits of this review.

\subsection{\texorpdfstring{Locating What a Claim Asserts}{Locating What a Claim Asserts}}
\label{sec:disc-participation}

 Our results show that GenAI-CST studies evaluate more than the tool and its output. \textbf{Interactional Dynamics} claims appeared in 82.2\% of papers, and 73.8\% of papers covered all three themes (Section \ref{sec:evaluation-dimensions}); experiential engagement, social impact, and adoption formed only from codes added during coding. This is consistent with GenAI's role: it proposes directions, generates content, and edits work \cite{singh2025systematic,heigl2026genai}, so the relationship between people and AI also becomes something to evaluate \cite{moruzzi2024user}, and the effects of co-creation reach beyond the work, to continued use and to other people. A study that ``evaluated co-creativity'' thus often makes several distinct claims, and readers need to ask which property each one concerns. Our first contribution, the 12 dimensions in three themes, provides a vocabulary for this.

 Comparison with an earlier framework shows where finer distinctions were needed. Relative to Karimi et al.'s evaluation targets \cite{karimi2018evaluating}, the creative-product target fell almost entirely into \textit{creative output/performance}, but the user-system interaction target split into four dimensions (Section \ref{sec:evaluation-dimensions}). The product may not have split because it is an object that can be judged directly, and creativity research broadly agrees on what to judge in it, mainly novelty and usefulness \cite{runco2012standard}. Interaction has no such agreement. Because the AI also contributes content, ``is the interaction good'' becomes four questions: is it easy to use and understand, can users control the AI, is the AI reliable, and how do people and AI divide the work. Each has its own line of research \cite{issak2025mosaaic,lee2004trust,rezwana2023cofi}, and the answers can differ: a system that is easy to use is not thereby reliable. The same holds across other dimensions. Better work does not mean that users' creative capability grew, and enjoying co-creation does not mean that users will keep using the system. A result on one dimension therefore cannot stand in for a result on another, and without separate dimensions such results are easily conflated.

   Within one dimension, claims can still concern different facets. Claims about how much control a design offers, how users exercise control, and whether users feel in control all fall under \textit{user agency/control}, which belongs to \textbf{System Affordances} because the design sets this control (Sections \ref{sec:rq1-coding} and \ref{sec:system-affordances}). We did not split dimensions further: dimensions and themes are defined by property, not by how it is measured, so that the grouping does not depend on evidence. A claim states which facet it concerns, and the evidence type records which facet was observed (Section \ref{sec:rq2-coding}). This follows measurement research, which separates a concept from its measurement \cite{flake2020measurement,wallach2025measurement}.

   In short, the 12 dimensions name the property a claim concerns and keep apart properties whose results cannot stand in for one another. Whether a claim is supported depends on its evidence, which Section \ref{sec:disc-claims} discusses.

\subsection{\texorpdfstring{How Well Evidence Supported Claims}{How Well Evidence Supported Claims}}
\label{sec:disc-claims}

 Our second contribution concerns how well evidence matched claims, which involves two checks. The first check is \textbf{fit}: whether the evidence addresses the claimed property and facet. Alignment was high overall, with 87.8\% of claims directly aligned, but for fit this largely reflects how claims were stated. Participant reports counted as direct support only for claims about what participants perceived or experienced (Section \ref{sec:rq2-coding}), and 665 of the 743 claims resting on reports alone were coded direct, mostly because they asserted a perception or experience. One likely reason is that questionnaires and interviews are the easiest evidence to collect in a single task, and they directly support claims about perception. Reviews of GenAI evaluation likewise report frequent subjective measures \cite{heigl2026genai}. Ahsan et al. \cite{ahsan2026measure} cautioned that claims about agency or ownership may be evaluated only through artifact metrics; in our corpus, this held for 3 of 251 such claims, which instead drew mainly on participant reports. High alignment therefore does not mean that claims about behavior were supported. When a claim is directly aligned, readers still need to ask which facet it concerns.

 The second check is \textbf{reach}: whether the inference stays within the participants and time frame of the evidence. Claims went beyond their evidence mainly for properties that become visible only beyond a single task. Partial alignment was proportionally most frequent in social impact, user creative capability, and trust and reliance (Section \ref{sec:alignment}), although agreement on partial codes was low (Section \ref{sec:coding-procedure}). Follow-up evidence was also scarce and mostly self-reported (Section \ref{sec:methods-evidence}). Claims about retained capability, sustained reliance, or later adoption were therefore rarely backed by behavior observed afterward. This matches a corpus of structured tasks with little follow-up; reviews of GenAI evaluation also report few longitudinal studies \cite{heigl2026genai,holzner2025genai}. Such problems belong to individual claims, not whole studies. Within one study, a claim about perceived control may be well supported while a claim about lasting skill development overreaches. Judging the study by its methods, or by the general principle that research questions and measures should align \cite{greenberg2008usability,remy2020evaluating}, seldom reveals such a gap. Our alignment code judged fit and reach together. In our corpus, stating claims as perceptions often secured fit, but reach became the main constraint once claims extended beyond a single session.

In short, alignment in our corpus was high but narrow: claims fit their evidence mostly by asserting perceptions, and their reach rarely extended beyond a single session.

\begin{figure*}[t]

  \centering

  \begin{subfigure}{\linewidth}
    \centering
    \includegraphics[width=\linewidth]{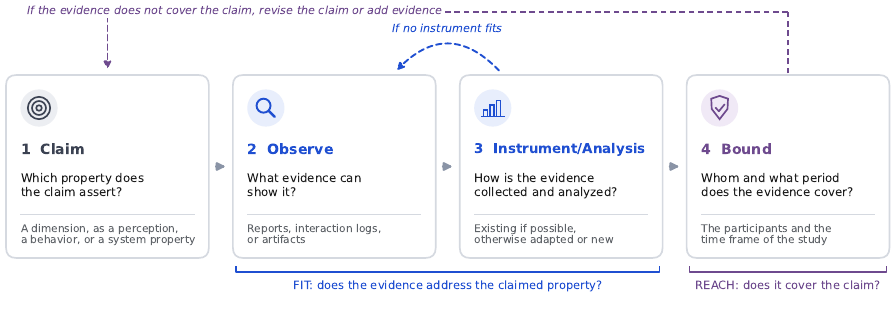}
    \caption{The claim-level workflow.}
    \label{fig:workflow-stages}
  \end{subfigure}
  \par\medskip
  \begin{subfigure}{0.49\linewidth}
    \centering
    \includegraphics[width=\linewidth]{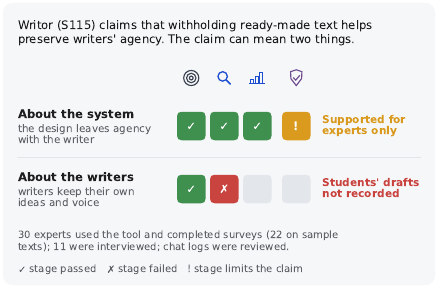}
    \caption{Within a study (Writor, S115).}
    \label{fig:workflow-within}
  \end{subfigure}\hfill
  \begin{subfigure}{0.49\linewidth}
    \centering
    \includegraphics[width=\linewidth]{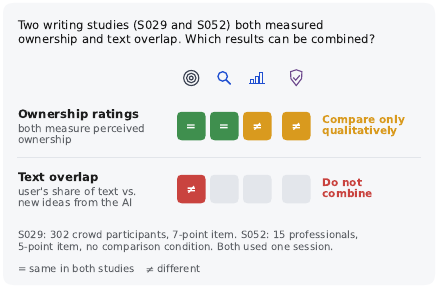}
    \caption{Between studies (S029 and S052).}
    \label{fig:workflow-between}
  \end{subfigure}
  \caption{\textbf{The claim-level workflow and its two uses.} (a) The four stages. Stages 2 and 3 check fit, whether the evidence addresses the claimed property; stage 4 checks reach, whether it covers the claim. Dashed arrows return to Observe when no suitable instrument exists and to Claim when the evidence does not cover the claim. (b) Within a study (Section~\ref{sec:disc-workflow}): Writor's claim that withholding ready-made text helps preserve writers' agency, taken as a claim about the system and as a claim about the writers. (c) Between studies (Section~\ref{sec:disc-comparing}): the ownership ratings of S029 and S052 match in property and evidence but differ in instrument and participants, so they can be compared only qualitatively; their text-overlap measures target different properties and are not combined. In (b) and (c), each column is one stage of (a).}
  \Description{Three panels. Panel a shows four cards in a row, Claim, Observe, Instrument/Analysis and Bound, each with a question; a bracket marks Observe and Instrument/Analysis as fit and Bound as reach; dashed arrows return from Instrument/Analysis to Observe and from Bound to Claim. Panel b shows Writor's claim in two rows of four cells: as a claim about the system, it passes stages 1 to 3 and is limited at Bound because only experts took part; as a claim about the writers, it fails at Observe because students' own drafts were not recorded. Panel c compares two writing studies: their ownership ratings are the same at stages 1 and 2 and differ at 3 and 4, so they can be compared only qualitatively; their text-overlap measures differ at stage 1 and are not combined.}
  \label{fig:evaluation-workflow}
\end{figure*}

\subsection{\texorpdfstring{A Claim-Level Workflow}{A Claim-Level Workflow}}
\label{sec:disc-workflow}

 As our third contribution, we propose a claim-level workflow that combines the two steps discussed above: specifying what a claim asserts (Section \ref{sec:disc-participation}) and checking the fit and reach of its evidence (Section \ref{sec:disc-claims}). The workflow has four stages (Figure \ref{fig:evaluation-workflow}). \begin{itemize}
\item \textbf{(1) Claim.} Name the property the claim asserts, using the 12 dimensions (Section \ref{sec:disc-participation}) or others, and state its facet. \item \textbf{(2) Observe.} Choose evidence that can show this facet, using the dimension's evidence profile (Table \ref{tab:evidence-by-dimension}) as a guide. If a behavior claim would rest mainly on participant reports, add interaction or artifact evidence, or restate the claim as a perception. \item \textbf{(3) Instrument/Analysis.} Select an instrument for that evidence: use an existing one if it measures the property, adapt one and report the changes if it measures only a related property, and develop one only when none is suitable, defining the property and sharing the items or coding rules. Follow this order, because it determines how many prior studies the results can be compared with. If no instrument can capture the property, return to Observe. \item \textbf{(4) Bound.} Check whether the participants and time frame of the evidence cover the claim; if they do not, narrow the claim or add evidence. \end{itemize}
This stepwise check from claim to evidence follows the logic of argument-based validation \cite{kane2013validating}, which breaks the interpretation of a measurement into a chain of inferences, such as from observations to a score and from the score to a wider domain, each of which needs evidence. The workflow applies this logic to evaluative claims in HCI studies: Claim states what is interpreted, Observe and Instrument/Analysis check whether the evidence addresses the property (fit), and Bound checks how far the inference extends (reach). It also adds what that logic does not provide: for each dimension, the evidence studies have actually used (Table \ref{tab:evidence-by-dimension}) and the instruments they used (Section \ref{sec:measurement-reporting}). Researchers can thus compare their choices at each stage with existing practice.

 The stages can be applied to a published study, such as Writor (S115) \cite{liu2026crafting}. The tool helps student writers revise through feedback and dialogue without producing copyable text. Thirty writing experts used the system and completed surveys; 11 were interviewed. The paper claims that withholding ready-to-use prose helps preserve writers' agency and voice. Judged by its methods, this is a careful multi-method evaluation; checked stage by stage, the judgment becomes more specific (Figure \ref{fig:workflow-within}): \begin{itemize}
\item \textbf{Claim} (which property?). The claim falls under \textit{user agency/\allowbreak{}control} but does not say which facet it concerns (Section \ref{sec:disc-participation}). It can mean how much control the design leaves to writers, a system facet, or how students actually exercise control, a behavior facet, such as keeping their own ideas while revising. \item \textbf{Observe} (what evidence can show it?). Experts' reports and interaction logs can show what the design does, but nothing recorded how students handled their own drafts, so the behavior facet has no evidence. \item \textbf{Instrument/\allowbreak{}Analysis} (how was the evidence collected and analyzed?). The surveys used five-point items developed for the study and were summarized descriptively, the interviews were coded thematically, and the chat logs were reviewed by hand, showing that the system seldom produced copyable text. This evidence directly supports the system facet, although the study-specific items limit comparison with other studies. \item \textbf{Bound} (whom and what period does it cover?). The participants were experts, 22 of whom worked on sample texts rather than their own writing, so even the system facet holds only for experts, not yet for students. \end{itemize}
The system facet thus passes fit but reaches only the experts; the behavior facet fails fit. Supporting it would require interaction evidence on how students handle feedback on their own work. The authors themselves acknowledge this limit and call for studies with students.

The same stages can guide a study before it is run. Suppose a team plans to claim that users of a music co-creation tool steer the AI's suggestions in practice: \begin{itemize}
\item \textbf{Claim.} The claim falls under \textit{user agency/control} and concerns its behavior facet: how users actually exercise control, not how much control the design offers or whether users feel in control. \item \textbf{Observe.} Behavior needs interaction evidence; most agency claims in our corpus used it (56.3\%; Table~\ref{tab:evidence-by-dimension}). The team plans to log whether users accept, modify, or reject each suggestion. \item \textbf{Instrument/Analysis.} The team first looks for an existing measure of steering. If none exists, it defines a log measure, such as the share of suggestions modified or rejected, and shares the coding rules. If the logs cannot show why users reject suggestions, the team returns to Observe to add other evidence. \item \textbf{Bound.} A single session supports only a claim about steering within that session; a claim about lasting control requires repeated sessions or follow-up.
\end{itemize}

The workflow can thus be used before a study, to choose evidence for each planned claim, and after it, to show which conclusions the evidence supports and how far each one reaches. Because the stages concern claims rather than particular methods, they also apply across creative domains, as the music example illustrates; what changes is the evidence available at Observe, such as revision histories in writing, version trails in visual design, or editing sessions in music. The differences between themes also held when writing or visual art papers were excluded (Section~\ref{sec:evidence-profiles}). Used this way, matching evidence to claims becomes a routine part of how evaluations are designed and reported.

\subsection[Using the Workflow Across Studies]{\texorpdfstring{Using the Workflow Across Studies}{Using the Workflow Across Studies}}
\label{sec:disc-comparing}

 This workflow also applies across studies. Within a study, the four stages   check whether a claim is   supported; across studies, the question is whether   results can be compared or combined. Our results show that this is often hard to judge, for reasons at three levels.  At the level of claims, claims under the same label can concern different facets, such as a perception or a behavior (Section \ref{sec:disc-participation}). At the level of evidence, claims within the same dimension rested on different evidence types (Table \ref{tab:evidence-by-dimension}). At the level of instruments, most were study-specific and often lacked reported reliability.   GenAI sharpens this problem: because systems play different roles, the same metric may measure different properties across systems~\cite{wallach2025measurement}.

Existing discussions offer two responses. One is standardization through shared instruments such as the CSI, NASA-TLX, and SUS, which provide valuable reference points when a construct is stable~\cite{cherry2014quantifying}. Yet a shared instrument does not mean a shared claim: in our corpus, the CSI supported claims in several dimensions. The other response holds that no single method fits all studies and that methods should be adapted and combined~  \cite{remy2020evaluating}. To keep comparison possible, it asks studies to state their theories and definitions~\cite{remy2020evaluating} and to report how instruments were chosen and modified~\cite{flake2020measurement}. Such reporting shows what each study measured, but not whether two studies measured the same property. Measurement theory and meta-analysis hold that results can be combined only if they measure the same construct~\cite{wallach2025measurement,deeks2026analysing}, yet this field lacks the shared description needed to make that judgment.  A  third approach, made possible by this work, is to compare studies \textit{by claim}: instruments may vary, but claims are described in a shared way, by the property they target, the evidence they rest on, and whom they cover, and whether results can be combined is judged claim by claim. The   dimensions and the four stages provide this   description.

The four stages follow the chain of measurement, from definition to operationalization to measurement context~\cite{wallach2025measurement}. \textit{Claim} checks the definition: whether two claims target the same   property  and facet. If not, the results   should be interpreted separately, even when names or methods match. If so, the remaining stages determine how the results can be combined. Results from different instruments cannot be compared as raw scores   but, when study designs are comparable, can be pooled as standardized effect sizes~\cite{deeks2026analysing}. Results from different evidence types reflect different facets of the property; they can corroborate each other but should not be merged into one estimate. Results from different participants or time frames may differ because of population or period, so a synthesis should state these differences and, where needed, analyze them separately. Divergence can then be traced to a stage before pooling rather than attributed to context afterwards.

 Two writing studies, S029 \cite{s029} and S052 \cite{s052}, illustrate this. Both measured ownership with a single post-task item and computed the overlap between the final text and AI-generated text, so by method they belong together. One involved 302 crowd participants writing essays with an LLM; the other, 15 theatre and film professionals co-writing scripts. At \textit{Claim}, both ownership ratings target perceived ownership, but the overlap metrics do not: one measured how much of the text came from the user, the other whether the system contributed new ideas. The overlap results should be interpreted separately. The ownership ratings also match at \textit{Observe}, as post-task self-reports. At \textit{Instrument/Analysis}, however, the items and scales differ (7-point and 5-point), and the second study had no comparison condition from which to compute an effect size, so the ratings can inform each other only qualitatively. At \textit{Bound}, the participants differ and both studies used a single session, so neither supports claims about lasting ownership. By method, the two studies   match; by claim, only the ownership ratings can inform each other.

Comparing  studies by claim also shows where to invest. A property that many claims define consistently but measure with scattered instruments merits a shared, validated instrument; a property whose definitions diverge needs conceptual work first. The two responses above thus do not conflict: standardization suits stable properties, flexible measurement suits emerging ones, and   the workflow shows which is which. Co-creativity should be not only observable within studies but also comparable across them.

\subsection{Scope and Limitations}
\label{sec:limitations}

 Several limitations bound the interpretation of this review. First, the corpus is limited to CHI by design (Section \ref{sec:search}). It excludes venues such as Creativity \& Cognition and ICCC, which are more interdisciplinary and may follow different evaluation practices; including them would likely surface further practices. The findings most likely to differ elsewhere are the scarcity of follow-up evaluation and the prevalence of participant reports. As such, our prevalence estimates characterize how CHI has evaluated GenAI-based creative interaction in structured tasks, not human-AI co-creativity research as a whole, although the claim-level approach can be applied to any venue. Applying it to other venues, such as computational creativity, where artifact metrics are common, would show whether their evidence practices differ.

Second, our eligibility criteria  require  structured tasks (E6, E7). This decision enabled comparison across evaluations in which the human-AI interaction being assessed was identifiable, but it excluded studies of unrestricted or purely naturalistic use of general-purpose GenAI systems. This sampling decision may also shape some of the prevalence patterns reported in the review. For example, studies with  structured tasks may be particularly likely to examine system affordances, interaction quality, and immediate user responses, while underrepresenting consequences that become visible only through unrestricted or longitudinal use. The relatively low prevalence of later follow-up should be interpreted as a characteristic of this corpus rather than of all GenAI-supported creative practice.

Third, the coding framework contains an interpretive component. The 12 consolidated dimensions were refined through directed content analysis, and the \textbf{System Affordances}, \textbf{Interactional Dynamics}, and \textbf{Co-Creative Gains} organization was subsequently developed through axial coding. These higher-order themes are conceptual groupings rather than statistically derived clusters, and alternative organizations of the same dimensions may be possible. Our grouping also departs from some existing frameworks; for example, MOSAAIC~\cite{issak2025mosaaic} treats initiative as part of control, whereas we place it under \textit{collaboration and communication} (Section~\ref{sec:system-affordances}). These choices follow the property each claim asserts and may differ for other purposes.

Fourth, extraction was conducted primarily by one researcher using a structured workbook and codebook, with substantively ambiguous cases discussed among the authors. This limitation is particularly relevant to the claim-evidence alignment analysis, because both the evaluative claim and its supporting evidence were reconstructed through the review process. A second coder therefore classified the delimited   claims and checked a sample of reconstructions against the source papers (Section~\ref{sec:coding-procedure}). The reconstructions were largely   faithful, but which claims were identified still rests mainly on one researcher's judgment.

Fifth, the review necessarily depends on what source papers reported. The absence of reported reliability- or validity-related evidence does not establish that no such assessment occurred during the research process; it indicates only that it was not available in the materials we coded.

Sixth, like any scoping review, ours may have missed eligible studies, and screening was conducted by one author.   The search retrieved every clearly eligible CHI paper cited by a recent scoping review (Section~\ref{sec:search}),   which suggests good recall for papers of that kind; remaining  omissions are more likely to have arisen during screening.  Our main between-theme differences rest on large   contrasts and held in three subsets of the corpus (Section \ref{sec:evidence-profiles}), so a small number of omitted papers would   be unlikely to reverse them. Even with these omissions and the restriction to CHI, the corpus of 202 papers is larger than those of the reviews in Table \ref{tab:prior-work}.

 Seventh, the literature is developing rapidly. Most papers in the corpus were published in the most recent CHI proceedings, and both GenAI capabilities and evaluation practices continue to change. Model families could not be compared because many systems combined several models, but the main between-theme differences held when only papers from 2024 onward were analyzed (Section \ref{sec:evidence-profiles}). The taxonomy and evidence patterns identified here should be understood as  an account of an emerging evaluation landscape rather than a closed set of categories.

\section{Conclusion}

This scoping review examined how 202 CHI papers  evaluate GenAI-based Creativity Support Tools  through  structured tasks, tracing 1,741 claims to their evidence. We identified 12  evaluation dimensions  in  three themes: \textbf{System Affordances}, \textbf{Interactional Dynamics}, and \textbf{Co-Creative Gains}. We also traced how these dimensions are made  observable through participant-reported, interaction-based, and artifact/performance-based  evidence.

   Evaluating human-GenAI co-creativity thus extends beyond creative outputs to what systems make available, how people and AI work together, and what co-creation leads to. Our review further shows that methodological adequacy belongs to individual claims rather than to methods or whole studies: it depends on whether the evidence fits the claimed property and how far the inference reaches. In our corpus, alignment was high but narrow: claims fit their evidence mostly by asserting perceptions, and their reach rarely extended beyond a single session.

           We synthesize these relationships into a claim-level workflow that makes evaluation choices and inferential boundaries explicit for each claim; its usefulness in practice remains to be tested. Across studies, where instruments are mostly study-specific, the same workflow shows which findings can be combined. Making co-creativity observable means stating, for each claim, what property it concerns, what was observed, and how far it reaches. We hope this makes human-AI co-creativity easier to evaluate and compare, and supports more rigorous evaluation in HCI.

\begin{acks}
Daijin Yang dedicates this work to the loving memory of his mother, Yi~Yu, who passed away on July~16, 2026, after a 13-year battle with multiple myeloma. Her wisdom and courage continue to guide him.
\end{acks}

\bibliographystyle{ACM-Reference-Format}
\bibliography{references}
\end{document}